\documentclass[11pt,a4paper]{article}

\usepackage[utf8]{inputenc}
\usepackage[T1]{fontenc}
\usepackage{amsmath,amssymb,amsthm,bm}
\usepackage{empheq}
\usepackage[margin=2.5cm]{geometry}
\usepackage{graphicx}
\usepackage{xcolor}
\usepackage{booktabs}
\usepackage{hyperref}
\usepackage{cleveref}
\usepackage[nocompress]{cite}
\usepackage{tikz}
\usepackage{authblk}
\newcommand{\R}{\mathbb{R}}
\newcommand{\x}{\bm{x}}
\newcommand{\n}{\bm{n}}
\newcommand{\uu}{\bm{u}}

\newcommand{\gv}{\bm{g}}

\newcommand{\I}{\mathbf{I}}
\newcommand{\bpsi}{\bm{\psi}}

\newcommand{\Gin}{\Gamma_{\rm in}}
\newcommand{\Gout}{\Gamma_{\rm out}}
\newcommand{\Gb}{\Gamma_{\rm b}}
\newcommand{\Gatm}{\Gamma_{\rm atm}}
\newcommand{\GD}{\Gamma_{D}}
\newcommand{\GN}{\Gamma_{N}}
\newcommand{\prgh}{p}
\newcommand{\drho}{\delta_{\rho}}
\newcommand{\dmu}{\delta_{\mu}}
\newcommand{\Nsnap}{N_{\rm snap}}
\theoremstyle{remark}
\newtheorem{remark}{Remark}

\numberwithin{equation}{section}

\title{Operator inference reduced order model for two-phase free-surface flows}
\author[1]{Cyrille Allery\thanks{\texttt{cyrille.allery@univ-lr.fr}}}
\author[1]{Carlos N\'u\~nez Fern\'andez\thanks{Corresponding author: \texttt{carlos.nunez$\_$fernandez@univ-lr.fr}}}
\author[1]{Erwan Liberge\thanks{\texttt{erwan.liberge@univ-lr.fr}}}

\affil[1]{LaSIE, UMR CNRS 7356, La Rochelle Université, Av. Michel Crépeau, 17042 La Rochelle Cedex 1, France}

\date{\today}

\begin{document}
\maketitle

\begin{abstract}
In this work, we present a non-intrusive Reduced Order Model (ROM) based on Operator Inference for two-phase Volume-of-Fluid simulations of water waves. Since the density and the viscosity are affine in the volume fraction, the continuous equations are polynomial, at most cubic, in the volume fraction and the velocity, and the structure of the reduced model is derived directly from them. This leads to a coupled reduced model for these two fields, with linear, quadratic and cubic terms, whose operators are inferred from projected snapshots by regularised least squares. Because of the cubic term, the number of unknown coefficients largely exceeds the number of training samples; the inference problems are therefore solved in their dual form, whose size only depends on the number of snapshots. The ROM is trained with snapshots computed by the finite volume solver olaFlow, and assessed on a parametric 2D wave flume and on a 3D wave tank with a pile, considering interpolation in the wave height and extrapolation in time. In the interpolation regime, the ROM yields small relative errors, with speed-ups of two to four orders of magnitude with respect to the full order model.
\end{abstract}


\section{Introduction}
\label{sec:intro}
Coastal erosion and marine flooding are a major threat to coastal ecosystems and infrastructures. Their prediction and mitigation rely on the numerical simulation of the underlying hydrodynamics, for which models of different complexity are available: the shallow water equations~\cite{Vreugdenhil1994}, Boussinesq-type and Serre--Green--Naghdi equations~\cite{Peregrine1967,Madsen1992}, or the Navier--Stokes equations (NSE). The high-fidelity simulation of these models, which we refer to as the Full Order Model (FOM), by Finite Element or Finite Volume methods has a large computational cost, due to large domains, fine meshes and strong nonlinearities. This cost limits their use in many-query contexts such as parametric studies or optimisation problems.

Reduced Order Models (ROMs) are surrogate models derived from the FOM that reduce the computational cost by several orders of magnitude while keeping a good accuracy, possibly with a priori or a posteriori error control~\cite{AlleryChaconMourad,EnriquePosteriori,SamueleJulia}. They can be classified as intrusive or non-intrusive. Intrusive ROMs, such as Proper Orthogonal Decomposition (POD)--Galerkin methods~\cite{KunischVolkwein2001}, project the FOM equations onto a low-dimensional space, and therefore require access to the equations and to their discretisation in the FOM solver. Non-intrusive (data-driven) ROMs only require snapshots of the FOM solution, and build the reduced solution by regression or interpolation in the reduced space~\cite{RozzaReview,TraianNNs}. Hybrid approaches, which combine a POD--Galerkin projection with a data-driven interpolation by Radial Basis Functions, have also been proposed ~\cite{RozzaStabileFVM,RozzaStabileRBF,Carlos2026Open,ALLERY2025102471}.

In this work, we apply ROMs to the two-phase incompressible NSE with a Volume-of-Fluid (VOF) description of the free surface~\cite{Hirt1981}. Unlike depth-averaged models, which assume a hydrostatic pressure and are only valid for long waves, this model resolves the velocity and pressure fields in water and air for any relative depth. It therefore captures frequency dispersion, strong nonlinearity and wave breaking, and provides the quantities needed to compute sediment transport or wave loads on structures, at the price of a much larger computational cost.

We build the ROM by Operator Inference (OpInf)~\cite{PeherstorferWillcox2016}. OpInf exploits the fact that many models in fluid mechanics, such as the incompressible Navier--Stokes~\cite{AlleryOpInf,Benner2022} or the shallow water equations, have a polynomial structure~\cite{Kramer2024}. It postulates a reduced model whose terms (linear, quadratic, \dots) reproduce this structure, and infers the reduced operators from projected snapshots by least squares, using the FOM solver only as a data generator. When the FOM is not polynomial, a variable transformation can sometimes recover this structure~\cite{Qian2020}. Under suitable conditions on the data, the inferred operators coincide with those of the intrusive POD--Galerkin projection~\cite{PeherstorferWillcox2016}. In practice, Tikhonov regularisation is required to compensate for scarce or noisy data and model misspecification~\cite{McQuarrie2021,Sawant2023}.

Most ROMs for free-surface flows have been developed for the shallow water equations. Intrusive POD--Galerkin ROMs have been applied to dam-break scenarios over real bathymetries~\cite{ZokagoaSoulaimani2012}, extended to include sediment concentration~\cite{LuoEtAl2015}, and combined with finite volume solvers~\cite{PabloFVMROM,IreneSamu}, where the nonlinear terms are approximated by hyper-reduction techniques such as the Discrete Empirical Interpolation Method ~\cite{DEIM}. These strategies require access to the equations and to the FOM solver. In a non-intrusive framework, POD has been combined with deep neural networks to propagate uncertainties in flood modelling~\cite{JacquierEtAl2021,AbdedouSoulaimani2021}, and neural networks alone have been used to approximate shallow water flows in simple configurations~\cite{BihloPopovych2022,BakongEtAl2023,KontolatiEtAl2024}. Moreover, transport-dominated problems such as the shallow water equations are known to have a slow decay of the POD eigenvalues, so that many snapshots and modes are needed~\cite{Greif2019}. To the best of our knowledge, ROMs for two-phase flows with interface-capturing methods such as VOF have received much less attention, although the sharp interface between water and air, transported by the waves, makes them particularly challenging for linear reduced spaces.

In this paper, we propose an OpInf ROM for two-phase VOF simulations of water waves. The structure of the reduced model is derived from the continuous equations: since the density and the viscosity are affine in the volume fraction, the equations are polynomial, at most cubic, in the volume fraction and the velocity, which leads to a coupled reduced model for these two fields with linear, quadratic and cubic terms. Because of the cubic term, the number of unknown coefficients largely exceeds the number of training samples. We therefore solve the regularised least-squares problems in their dual form, whose size only depends on the number of snapshots. Finally, the ROM is assessed on a parametric 2D wave flume and on a 3D wave tank with a pile, both simulated with olaFlow~\cite{olaflow}, considering interpolation in the wave height and extrapolation in time. The ROM accurately reproduces both the global fields and local quantities, such as the free-surface elevation and the velocity at probes, with speed-ups of several orders of magnitude with respect to the FOM.

The paper is organised as follows. Section~\ref{sec:model} states the continuous two-phase model and its structure. Section~\ref{sec:rom} presents the operator inference reduced model: the POD bases, the structure of the reduced model and the inference of the reduced operators. Section~\ref{sec:results} reports the numerical results for the 2D wave flume, Section~\ref{sec:3d} those for the 3D wave tank, and Section~\ref{sec:conclusion} draws the conclusions.
% =====================================================================
\section{Two-phase free-surface flow model}\label{sec:model}
% =====================================================================
In this Section, we introduce the governing equations and the structure of the FOM, on which the reduced model of the next Section is based.
\subsection{Geometry and phases}
The flow takes place in a bounded domain $\Omega\subset\R^d$, with $d=2,3$, with coordinates $\x=(x,y,z)$ ($z$ vertical, pointing upwards), during a time interval $(0,T)$. We denote by $\Gamma=\partial\Omega$ its boundary, by $\n$ the outward unit normal to $\Gamma$, and by $\gv=(0,0,-g)$ the gravity vector. The boundary is split into two disjoint parts, $\Gamma=\overline{\GD}\cup\overline{\GN}$:
\begin{itemize}
\item $\GD$ is the part of the boundary on which the velocity is prescribed: wave-makers, walls and absorbing boundaries;
\item $\GN$ is an open boundary in contact with the atmosphere.
\end{itemize}

The domain is filled with two immiscible, incompressible, viscous Newtonian fluids, water (subscript $w$) and air (subscript $a$), with constant densities $\rho_w,\rho_a$ and constant dynamic viscosities $\mu_w,\mu_a$. Following the Volume-of-Fluid (VOF) approach, both phases are described by a single set of equations in the whole domain, and the phases are identified by the volume fraction of water $\alpha(\x,t)\in[0,1]$: $\alpha=1$ in the water and $\alpha=0$ in the air. The free surface $\Sigma(t)$ is the interface between the regions $\alpha=1$ and $\alpha=0$; it is located inside $\Omega$ and moves with the flow. The density and the viscosity of the mixture are the averages
\begin{equation}\label{eq:mixture}
\rho(\alpha)=\rho_a+ \drho\alpha,\qquad \mu(\alpha)=\mu_a+\dmu\,\alpha,\qquad \drho:=\rho_w-\rho_a,\quad \dmu:=\mu_w-\mu_a ,
\end{equation}
which are affine functions of $\alpha$.

\subsection{Governing equations}\label{sec:bc}
Let us consider $p_{\rm tot}$ the pressure. We use the modified pressure
\[
\prgh:=p_{\rm tot}-\rho(\alpha)\,\gv\cdot\x ,
\]
which removes the hydrostatic part of the pressure: since $\nabla(\rho\,\gv\cdot\x)=\rho\gv+(\gv\cdot\x)\nabla\rho$, the pressure and gravity forces satisfy $-\nabla p_{\rm tot}+\rho\gv=-\nabla\prgh-(\gv\cdot\x)\nabla\rho$. We also denote by
\[
\Gamma^-(t)=\{\x\in\Gamma:\ \uu(\x,t)\cdot\n(\x)<0\},\qquad \Gamma^+(t)=\Gamma\setminus\Gamma^-(t),
\]
the parts of the boundary where the flow enters and leaves the domain at time $t$. Moreover, we consider $\lambda\in\Lambda\subset\R$ the physical parameters and the data of the problem depend on it. 

The unknowns are the velocity $\uu(\x,t)\in\R^d$, the modified pressure $\prgh(\x,t)\in\R$ and the volume fraction $\alpha(\x,t)\in[0,1]$, which satisfy
\begin{subequations}\label{eq:strong}
\begin{empheq}[left=\empheqlbrace]{align}
\partial_t(\rho(\alpha)\uu)+\nabla\cdot(\rho(\alpha)\,\uu\otimes\uu)\qquad& \notag\\
-\nabla\cdot\big(\mu(\alpha)\nabla \uu \big)+\nabla\prgh+(\gv\cdot\x)\nabla\rho(\alpha)&=\bm{0} &&\text{in }\Omega\times(0,T),\label{eq:mom}\\
\nabla\cdot\uu&=0 &&\text{in }\Omega\times(0,T),\label{eq:cont}\\
\partial_t\alpha+\nabla\cdot(\alpha\,\uu)&=0 &&\text{in }\Omega\times(0,T),\label{eq:vof}\\
\uu&=\uu_D &&\text{on }\GD\times(0,T), \label{eq:bc-D}\\
\big(\mu(\alpha)\nabla \uu-\prgh\,\I\big)\n&=\bm 0 &&\text{on }\GN\times(0,T), \label{eq:bc-atm}\\
\alpha&=\alpha_D &&\text{on }\Gamma^-(t),\ t\in(0,T), \label{eq:bc-alpha}\\
\uu(\cdot,0)=\uu_0,\qquad \alpha(\cdot,0)&=\alpha_0 &&\text{in }\Omega,\label{eq:ic}
\end{empheq}
\end{subequations}
where $\I$ is the identity tensor, $\uu_D$ is the Dirichlet condition prescribed on $\GD$; we have imposed ``do-nothing'' condition on the open boundary and $\alpha_D$ is the condition we have imposed when the flow enters. The initial conditions for $\uu$ and $\alpha$ are $\uu_0$ and $\alpha_0$.

We do not address the well-posedness of \eqref{eq:strong}; see \cite{ChaconFS} for the analysis of a related Level Set model.

\paragraph{Non-conservative form.} By \eqref{eq:mixture}, \eqref{eq:cont} and \eqref{eq:vof}, $\partial_t\rho+\nabla\cdot(\rho\uu)=\drho\,(\partial_t\alpha+\uu\cdot\nabla\alpha)+\rho\,\nabla\cdot\uu=0$, so that the density is also transported by the flow. Hence $\partial_t(\rho\uu)+\nabla\cdot(\rho\uu\otimes\uu)=\rho(\partial_t\uu+\uu\cdot\nabla\uu)+\big(\partial_t\rho+\nabla\cdot(\rho\uu)\big)\uu=\rho(\partial_t\uu+\uu\cdot\nabla\uu)$, and \eqref{eq:mom}, \eqref{eq:vof} can be written as
\begin{subequations}\label{eq:nc}
\begin{align}
\rho(\alpha)\big(\partial_t\uu+\uu\cdot\nabla\uu\big)-\nabla\cdot\big(\mu(\alpha)\nabla\uu\big)+\nabla\prgh+(\gv\cdot\x)\nabla\rho(\alpha)&=\bm{0}, \label{eq:mom-nc}\\
\partial_t\alpha+\uu\cdot\nabla\alpha&=0. \label{eq:vof-nc}
\end{align}
\end{subequations}

\paragraph{Structure of the equations.} Since the density and the viscosity \eqref{eq:mixture} depend linearly on $\alpha$, every term of \eqref{eq:nc} is a product of the unknowns $\alpha$ and $\uu$ (or of their derivatives) with constant coefficients. Expanding $\rho(\alpha)$ and $\mu(\alpha)$, equations \eqref{eq:nc} read
\begin{align*}
&\partial_t\alpha+\underbrace{\uu\cdot\nabla\alpha}_{\uu,\,\alpha}=0,\\[2pt]
&\rho_a\,\partial_t\uu+\underbrace{\drho\,\alpha\,\partial_t\uu}_{\alpha,\,\uu}
+\underbrace{\drho\,(\gv\cdot\x)\nabla\alpha}_{\alpha}
-\underbrace{\mu_a\nabla\cdot\nabla\uu}_{\uu}
-\underbrace{\dmu\,\nabla\cdot\big(\alpha\,\nabla\uu\big)}_{\alpha,\,\uu}\\
&\qquad+\underbrace{\rho_a\,\uu\cdot\nabla\uu}_{\uu,\,\uu}
+\underbrace{\drho\,\alpha\,\uu\cdot\nabla\uu}_{\alpha,\,\uu,\,\uu}
+\nabla\prgh=\bm 0,
\end{align*}
where the unknowns that appear in each term are indicated below it. Each term is thus linear in one unknown, or a product of two unknowns, or, in the convection with variable density, of three unknowns; no other function of the unknowns appears. This is a consequence of the VOF description: in Level Set formulations, $\rho$ and $\mu$ are regularised Heaviside functions of the Level Set function, which introduces nonlinearities of a different type.

% =====================================================================
\section{Reduced order model}\label{sec:rom}
% =====================================================================
In this Section, we will describe the ROM procedure that it is applied to the FOM previously defined. We start by describing briefly the OpInf procedure, the ROM approach and the least-squares minimization problems with their dual formulation.
\subsection{Operator inference}
We build the reduced model by operator inference (OpInf) \cite{PeherstorferWillcox2016}. The method consists of three steps:
\begin{enumerate}
\item Compute reduced bases by POD of snapshots of the full order solution, computed with any numerical solver (Section~\ref{sec:pod}).
\item Propose a reduced model whose structure is dictated by the terms of the continuous equations (Section~\ref{sec:ident-models}).
\item Infer the coefficients of the reduced model (the reduced operators) by regularised least squares, so that the projected snapshots satisfy the reduced model as well as possible (Sections~\ref{sec:ident}--\ref{sec:dual}).
\end{enumerate}
The method is non-intrusive: the reduced operators are never computed from the equations or from the full order solver, which is only used to generate the snapshots. Here, OpInf is applied to the coupled system \eqref{eq:nc} for the volume fraction and the velocity.

\subsection{Snapshots and POD}\label{sec:pod}
We will consider a multiparametric ROM setting. Let $\{\lambda_k\}_{k=1}^{N_\lambda}\subset\Lambda$ be the training parameters and $\{t_n\}_{n=0}^{N_t}$, $t_{n+1}=t_n+\Delta t$, the snapshot instants. For each $(\lambda_k,t_n)$, a high-fidelity simulation of \eqref{eq:strong}, the full order model (FOM), provides the fields $\alpha(\cdot,t_n;\lambda_k)$ and $\uu(\cdot,t_n;\lambda_k)$. We compute by a POD procedure \cite{KunischVolkwein2001}, with the $L^2(\Omega)$ inner product $(f,g)=\int_\Omega fg\,d\x$, orthonormal bases $\{\phi_i\}_{i=1}^{N_\alpha}$ of the snapshots of $\alpha$ and $\{\bpsi_i\}_{i=1}^{N_u}$ of the snapshots of $\uu$, and approximate
\begin{equation}\label{eq:pod}
\alpha(\x,t;\lambda)\approx\alpha_r=\sum_{i=1}^{N_\alpha}a_i(t;\lambda)\,\phi_i(\x),\qquad
\uu(\x,t;\lambda)\approx\uu_r=\sum_{i=1}^{N_u}b_i(t;\lambda)\,\bpsi_i(\x).
\end{equation}
The projected snapshots are $a_i^n(\lambda_k)=(\alpha(\cdot,t_n;\lambda_k),\phi_i)$ and $b_i^n(\lambda_k)=(\uu(\cdot,t_n;\lambda_k),\bpsi_i)$.

\begin{remark}\label{remark:divmodes}
Since the modes are linear combinations of the snapshots, which satisfy \eqref{eq:cont}, the velocity modes are divergence-free, $\nabla\cdot\bpsi_i=0$. Hence, when the momentum equation is projected onto these modes, the pressure term reduces to a boundary integral, $(\nabla\prgh,\bpsi_i)=\int_\Gamma\prgh\,\bpsi_i\cdot\n\,d\Gamma$, which only remains on the boundaries where a non-zero normal velocity is prescribed (the wave-maker and the outlet). This contribution is not computed explicitly but included in the source terms $\lambda S^u_i$, so that the pressure is not an unknown of the reduced model.
\end{remark}

Moreover, we note that by \eqref{eq:mixture}, the reduced density and viscosity are affine in the coefficients $a_i$:
\begin{equation}\label{eq:rho-mu-r}
\rho(\alpha_r)=\rho_a+\drho\sum_{i=1}^{N_\alpha}a_i\phi_i,\qquad \mu(\alpha_r)=\mu_a+\dmu\sum_{i=1}^{N_\alpha}a_i\phi_i .
\end{equation}

\subsection{Proposed reduced model}\label{sec:ident-models}
The reduced model has the structure of the non-conservative equations \eqref{eq:nc}: each of their terms, evaluated at the reduced approximations \eqref{eq:pod} and projected onto the modes $\phi_i$ and $\bpsi_i$. We thus look for a coupled reduced model of the form
\begin{align}
\frac{da_i}{dt}+\lambda S^\alpha_i+\sum_{j=1}^{N_{\alpha}} \sum_{l=1}^{N_u}Q_{ijl}\,a_jb_l&=0, && i=1,\dots,N_\alpha, \label{eq:rom-vof}\\
\frac{db_i}{dt}+\lambda S^u_i+\sum_{j=1}^{N_{\alpha}}B_{ij}a_j+\sum_{j=1}^{N_u}G^u_{ij}b_j+\sum_{j=1}^{N_{\alpha}}\sum_{k=1}^{N_u} G^\alpha_{ijk}a_jb_k\qquad& \notag\\
+\sum_{j=1}^{N_{\alpha}}\sum_{k=1}^{N_u}N_{ijk}b_jb_k+\sum_{j=1}^{N_{\alpha}}\sum_{k=1}^{N_u} \sum_{l=1}^{N_u}T_{ijkl}a_jb_kb_l&=0, && i=1,\dots,N_u, \label{eq:rom-mom}
\end{align}
where all the coefficients are unknown and will be inferred from the projected snapshots. Table~\ref{tab:terms} gives the term of \eqref{eq:nc} associated with each term of \eqref{eq:rom-vof}--\eqref{eq:rom-mom}.

\begin{table}[ht!]
\centering\small
\renewcommand{\arraystretch}{1.3}
\begin{tabular}{@{}p{3.3cm}p{7.6cm}p{3.6cm}@{}}
\toprule
Reduced term & Term of \eqref{eq:nc} & Type\\
\midrule
\multicolumn{3}{@{}l}{\emph{Transport equation \eqref{eq:rom-vof}}}\\
$da_i/dt$ & $\partial_t\alpha$ & time derivative\\
$\sum_{j,l}Q_{ijl}\,a_jb_l$ & $\uu\cdot\nabla\alpha$ (transport) & bilinear in $(\bm a,\bm b)$\\
$\lambda S^\alpha_i$ & boundary conditions: inflow of water through $\Gamma^-(t)$ & source\\
\midrule
\multicolumn{3}{@{}l}{\emph{Momentum equation \eqref{eq:rom-mom}}}\\
$db_i/dt$ & $\rho(\alpha)\,\partial_t\uu$ (inertia) & time derivative\\
$\sum_jB_{ij}a_j$ & $(\gv\cdot\x)\nabla\rho(\alpha)=\drho\,(\gv\cdot\x)\nabla\alpha$ (hydrostatic) & linear in $\bm a$\\
$\sum_jG^u_{ij}b_j$ & $-\mu_a\Delta \uu$ (viscosity of the air) & linear in $\bm b$\\
$\sum_{j,k}G^\alpha_{ijk}a_jb_k$ & $-\dmu\,\nabla\cdot(\alpha\nabla \uu)$ (viscosity contrast) & bilinear in $(\bm a,\bm b)$\\
$\sum_{j,k}N_{ijk}b_jb_k$ & $\rho_a\,\uu\cdot\nabla\uu$ (convection, air density) & quadratic in $\bm b$\\
$\sum_{j,k,l}T_{ijkl}a_jb_kb_l$ & $\drho\,\alpha\,\uu\cdot\nabla\uu$ (convection, density contrast) & cubic in $(\bm a,\bm b,\bm b)$\\
$\lambda S^u_i$ & boundary conditions: prescribed velocity, boundary stresses and pressure & source\\
\bottomrule
\end{tabular}
\caption{Origin of the terms of the reduced model \eqref{eq:rom-vof}--\eqref{eq:rom-mom} from the continuous equations \eqref{eq:nc}.}
\label{tab:terms}
\end{table}

For simplicity, the inertia term is represented in \eqref{eq:rom-mom} only by the time derivative
of the reduced coefficients; the contribution of $\delta_\rho\, \alpha\, \partial_t \boldsymbol{u}$ is accounted by the inferred operators. The source terms gather all the contributions of the boundary conditions. Since the POD is applied to $\alpha$ and $\uu$ themselves, the modes do not satisfy the boundary conditions, and these enter the projected equations through boundary terms: in the transport equation, the flux of water entering the domain through $\Gamma^-(t)$, where the inflow condition \eqref{eq:bc-alpha} is imposed; in the momentum equation, the boundary integrals of the viscous stresses and of the pressure on $\GD$ (they vanish on $\GN$ by \eqref{eq:bc-atm}). These contributions are driven by the data $\uu_D$, $\alpha_D$; they are therefore modelled by the terms $\lambda S^\alpha_i$ and $\lambda S^u_i$. The cubic term $T_{ijkl}$ is the reduced counterpart of the convection with variable density, and is a direct consequence of $\rho$ being affine in $\alpha$.

\paragraph{Time discretisation.} For simplicity, we consider that system \eqref{eq:rom-vof}--\eqref{eq:rom-mom} is discretised with an explicit Euler scheme with time step $\Delta t$: given $(\bm a^n,\bm b^n)$, we compute $\bm a^{n+1}$ from
\begin{equation}\label{eq:C1}
\frac{a_i^{n+1}-a_i^n}{\Delta t}+\lambda S^\alpha_i+\sum_{j=1}^{N_{\alpha}}\sum_{l=1}^{N_u}Q_{ijl}\,a^n_jb^n_l=0,\qquad i=1,\dots,N_\alpha,
\end{equation}
and then $\bm b^{n+1}$ from
\begin{equation}\label{eq:C2}
\begin{split}
\frac{b_i^{n+1}-b_i^n}{\Delta t}+\lambda S^u_i&+\sum_{j=1}^{N_{\alpha}}B_{ij}a^{n+1}_j+\sum_{j=1}^{N_u}G^u_{ij}b^n_j+\sum_{j=1}^{N_{\alpha}}\sum_{k=1}^{N_u}G^\alpha_{ijk}a^{n+1}_jb^n_k\\
&+\sum_{j=1}^{N_{u}}\sum_{k=1}^{N_u}N_{ijk}b^n_jb^n_k+ \sum_{j=1}^{N_{\alpha}}\sum_{k=1}^{N_u} \sum_{l=1}^{N_u}T_{ijkl}a^{n+1}_jb^n_kb^n_l=0,\qquad i=1,\dots,N_u,
\end{split}
\end{equation}
that is, the volume fraction is first advanced with the velocity at $t_n$, and the velocity is then advanced with the new volume fraction. The time step $\Delta t$ is the sampling interval of the snapshots. Both \eqref{eq:C1} and \eqref{eq:C2} are linear in the unknown coefficients, which are inferred as described next.

\subsection{Inference of the reduced operators}\label{sec:ident}
Equations \eqref{eq:C1} and \eqref{eq:C2} share the same structure: for the reduced state $\bm z=\bm a$ in \eqref{eq:C1} and $\bm z=\bm b$ in \eqref{eq:C2}, the $i$-th equation reads
\[
\frac{z_i^{n+1}-z_i^n}{\Delta t}+\bm\theta^n(\lambda)^{\!\top}\bm X_i=0,
\]
where $\bm X_i\in\R^{N_X}$ are the unknown coefficients of the $i$-th equation and $\bm\theta^n(\lambda)\in\R^{N_X}$ is a feature vector built from $(\bm a^n,\bm b^n)$ in \eqref{eq:C1} and from $(\bm a^{n+1},\bm b^n)$ in \eqref{eq:C2} (Table~\ref{tab:features}). With the projected snapshots $a_i^n(\lambda_k)$, $b_i^n(\lambda_k)$ of Section~\ref{sec:pod}, let
\[
r_i^n(\lambda_k)=\frac{z_i^{n+1}(\lambda_k)-z_i^n(\lambda_k)}{\Delta t},\qquad
\mathrm{Res}_i(\lambda_k,t_n)=r_i^n(\lambda_k)+\bm\theta^n(\lambda_k)^{\!\top}\bm X_i .
\]
The coefficients are computed by minimising, for each $i$ independently,
\begin{equation}\label{eq:ls}
J_i(\bm X_i)=\frac12\sum_{k=1}^{N_\lambda}\sum_{n=0}^{N_t-1}\mathrm{Res}_i(\lambda_k,t_n)^2+\frac12\,\bm X_i^\top W\bm X_i,
\end{equation}
with $W$ a diagonal, positive definite regularisation matrix with one weight per block of coefficients. The optimality condition $\nabla J_i(\bm X_i)=0$ gives the regularised normal equations
\begin{equation}\label{eq:normal}
(A+W)\bm X_i=-\bm c_i,\qquad A=\sum_{k,n}\bm\theta^n(\lambda_k)\bm\theta^n(\lambda_k)^{\!\top},\qquad \bm c_i=\sum_{k,n}r_i^n(\lambda_k)\,\bm\theta^n(\lambda_k).
\end{equation}
For each of the two equations, $A$ and $W$ do not depend on $i$, so a single factorisation of $A+W$ serves all modes. Since $W$ is positive definite, $A+W$ is symmetric positive definite and \eqref{eq:normal} has a unique solution, which is the unique minimiser of the strictly convex functional $J_i$. Since all the features are computed from the projected snapshots, including $\bm a^{n+1}(\lambda_k)$ in \eqref{eq:C2}, no reduced solution is needed during the training, and the inference problems for \eqref{eq:C1} and \eqref{eq:C2} are independent. Online, the inferred model is integrated with the scheme \eqref{eq:C1}--\eqref{eq:C2}.

\begin{table}[ht!]
\centering
\renewcommand{\arraystretch}{1.25}
\small
\begin{tabular}{@{}l p{5.2cm} p{4.6cm} p{3.2cm}@{}}
\toprule
Equation & $\bm X_i$ & $\bm\theta^n(\lambda_k)$ & $N_X$\\
\midrule
\eqref{eq:C1} & $S^\alpha_i$, $(Q_{ijl})_{j,l}$ & $\lambda_k$, $a^n_jb^n_l$ & $1+N_\alpha N_u$\\
\eqref{eq:C2} & $S^u_i$, $(B_{ij})_j$, $(G^u_{ij})_j$, $(G^\alpha_{ijk})_{j,k}$, $(N_{ijk})_{j,k}$, $(T_{ijkl})_{j,k,l}$ & $\lambda_k$, $a^{n+1}_j$, $b^n_j$, $a^{n+1}_jb^n_k$, $b^n_jb^n_k$, $a^{n+1}_jb^n_kb^n_l$ & $1+N_\alpha+N_u+N_\alpha N_u$ $+N_u^2+N_\alpha N_u^2$\\
\bottomrule
\end{tabular}
\caption{Unknowns and feature vectors of the two equations of the inferred model (all features evaluated at $\lambda_k$). The regularisation matrices are $W_\alpha = \mathrm{diag}(\omega_S,\ \omega_Q I_{N_\alpha N_u})$ for \eqref{eq:C1} and $W_u = \mathrm{diag}\big(\omega_S,\ \omega_{\rm lin} I_{N_\alpha + N_u + N_\alpha N_u},\ \omega_{\rm nl} I_{N_{u}^2 + N_{\alpha}N_u^2}\big)$ for \eqref{eq:C2}.}
\label{tab:features}
\end{table}

\subsection{Dual formulation}\label{sec:dual}
Solving the normal equations \eqref{eq:normal} requires assembling and factorising the matrix $A+W\in\R^{N_X\times N_X}$, which costs $O(N_X^2)$ in memory and $O(N_X^3)$ in operations and quickly becomes unaffordable as $N_X$ grows. When $N_X\gg\Nsnap$, it is much cheaper to solve \eqref{eq:normal} in its dual form, which is the classical dual formulation of ridge regression \cite{SaundersEtAl1998}. The resulting linear system has size $\Nsnap\times\Nsnap$ and does not depend on $N_X$. Moreover, its matrix is the same for all modes $i$ of a given equation, so it only needs to be factorised once.

Let $\Theta\in\R^{\Nsnap\times N_X}$ be the matrix whose rows are the $\bm\theta^n(\lambda_k)^{\top}$, and let $\bm r_i\in\R^{\Nsnap}$ be the vector of the $r_i^n(\lambda_k)$. Problem \eqref{eq:ls} is equivalent to
\[
\min_{\bm X,\bm\varepsilon}\ \tfrac12|\bm\varepsilon|^2+\tfrac12\bm X^\top W\bm X\quad\text{subject to}\quad\bm\varepsilon=\Theta\bm X+\bm r_i ,
\]
whose Lagrangian is $\mathcal L(\bm X,\bm\varepsilon,\bm p)=\tfrac12|\bm\varepsilon|^2+\tfrac12\bm X^\top W\bm X+\bm p^\top(\Theta\bm X+\bm r_i-\bm\varepsilon)$. Stationarity with respect to $(\bm X,\bm\varepsilon)$ gives $\bm\varepsilon^\star=\bm p$ and $\bm X^\star=-W^{-1}\Theta^\top\bm p$, and, substituting into $\mathcal L$, the dual problem is
\[
\max_{\bm p\in\R^{\Nsnap}}\ -\tfrac12\bm p^\top(I+\mathsf K)\bm p+\bm p^\top\bm r_i,\qquad \mathsf K:=\Theta W^{-1}\Theta^\top\in\R^{\Nsnap\times\Nsnap},
\]
so that
\begin{equation}\label{eq:dual}
(I+\mathsf K)\,\bm p_i=\bm r_i,\qquad \bm X_i=-W^{-1}\Theta^\top\bm p_i .
\end{equation}
Since the primal problem is a convex quadratic problem with linear equality constraints, strong duality holds. Equivalently, the identity $(\Theta^\top\Theta+W)^{-1}\Theta^\top=W^{-1}\Theta^\top(\Theta W^{-1}\Theta^\top+I)^{-1}$, which follows from $\Theta^\top(\Theta W^{-1}\Theta^\top+I)=(\Theta^\top\Theta+W)W^{-1}\Theta^\top$, shows that the solution $\bm X_i=-(A+W)^{-1}\Theta^\top\bm r_i$ of \eqref{eq:normal} coincides with \eqref{eq:dual}. Matrix $I+\mathsf K$ is symmetric positive definite and independent of $i$: one Cholesky factorisation (for example) of size $\Nsnap$ serves all modes.

% =====================================================================
\section{Numerical results}\label{sec:results}
% =====================================================================
In this section, we present two different numerical tests in order to see the efficiency and accuracy of the OpInf--ROM approach we have proposed in the previous Section \ref{sec:rom}. We start with a 2D numerical experiment to test the proposed ROM and then, to extend to a more complex problem, we present a 3D case. For the FOM, both cases are computed with OlaFlow \cite{olaflow}, specific library of OpenFOAM for wave problems, and we have used Python for the OpInf. All the numerical results presented in this work have been obtained on a computer equipped with an Intel Core i7-9850H processor (6 cores, 12 threads, 2.60\,GHz base frequency, up to 4.60\,GHz) with 12\,MB of L3 cache, and 32\,GB of RAM.

\subsection{Two-dimensional test: Numerical Wave Flume}\label{sec:testcase2D}

We consider the test ``Wave Flume $2D$'' \cite{HigueraEtAl2013}. First, we will briefly describe the problem, the vertical coordinate $z$ is measured from the bottom, so that the domain is the rectangle $\Omega=(0,L)\times(0,Z)$, with water depth $h=0.4$\,m, $L=20m$ and $Z=0.7m$. Its boundary is split into four patches, $\Gamma=\Gin\cup\Gout\cup\Gb\cup\Gatm$: the wave-maker (inlet, $x=0$), the absorbing outlet ($x=L$), the bottom ($z=0$) and the atmosphere ($z=Z$). In the notation of Section~\ref{sec:model}, $\GD=\Gin\cup\Gb\cup\Gout$ and $\GN=\Gatm$.

Regular waves of height $H$ and period $T_w=3$\,s are generated at $\Gin$ by Stokes theory \cite{SkjelbreiaHendrickson1960,Airy1845,DeanDalrymple1991}, and the wave height is the physical parameter of the reduced model, $\lambda:=H$. We denote by
\[
\eta(t;\lambda)=\frac{\lambda}{2}\cos(\omega t+\psi)+O(\lambda^2),\qquad \omega=\frac{2\pi}{T_w},
\]
the free-surface elevation of the generated wave, and by $\uu_{\rm S}(z,t;\lambda)=\uu_{\rm S}(z,t;H,T_w,h)$ its velocity profile given by the Stokes theory, which is $O(\lambda)$ at leading order. At $\Gout$, the waves are absorbed with the 2D active absorption of olaFlow, based on shallow-water theory, which imposes the velocity
\[
\uu=-\sqrt{g/h}\,\eta_R(t)\,\n,\qquad \eta_R=\eta_M-\eta_T,
\]
where $\eta_R$ is the elevation of the reflected wave, $\eta_T$ the target elevation ($\eta_T=0$ at a purely absorbing boundary) and
\begin{equation}\label{eq:etaM}
\eta_M(t)=\int_{0}^{Z}\alpha(L,z,t)\,dz-h
\end{equation}
the free-surface elevation measured at the outlet. The boundary conditions imposed in the FOM are listed in Table~\ref{tab:bc}.

These conditions correspond to problem \eqref{eq:strong} with the data
\begin{equation}\label{eq:data-flume}
\uu_D=\begin{cases}
\uu_{\rm S}(z,t;\lambda) & \text{on }\Gin,\\
-\sqrt{g/h}\,\eta_R(t)\,\n & \text{on }\Gout,\\
\bm 0 & \text{on }\Gb,
\end{cases}
\qquad
\alpha_D=\begin{cases}
1 & \text{on }\Gin,\ z\le\eta(t;\lambda) + h,\\
0 & \text{on }\Gin,\ z>\eta(t;\lambda) + h,\\
0 & \text{on }\Gatm,
\end{cases}
\end{equation}
as follows.

\begin{table}[ht!]
\centering\small
\renewcommand{\arraystretch}{1.3}
\begin{tabular}{@{}l p{4.2cm} p{4.6cm} l@{}}
\toprule
Patch & $\alpha$ & $\uu$ & $\prgh$\\
\midrule
$\Gin$ & $\alpha=1$ if $z\le h + \eta(t)$, $\alpha=0$ if $z>h + \eta(t)$ & $\uu=\uu_{\rm S}(z,t;\lambda)$ & $\partial_{\n}\prgh=0$\\
$\Gout$ & $\partial_{\n}\alpha=0$ & $\uu=-\sqrt{g/h}\,\eta_R\,\n$ & $\partial_{\n}\prgh=0$\\
$\Gb$ & $\partial_{\n}\alpha=0$ & $\uu=\bm 0$ & $\partial_{\n}\prgh=0$\\
$\Gatm$ & $\alpha=0$ (inflow), $\partial_{\n}\alpha=0$ (outflow) & $\uu=\bm 0$ (inflow), $\partial_{\n}\uu=\bm 0$ (outflow) & $\prgh=0$\\
\bottomrule
\end{tabular}
\caption{Test case \ref{sec:testcase2D}: Boundary conditions of the wave flume test case, as imposed in the FOM.}
\label{tab:bc}
\end{table}

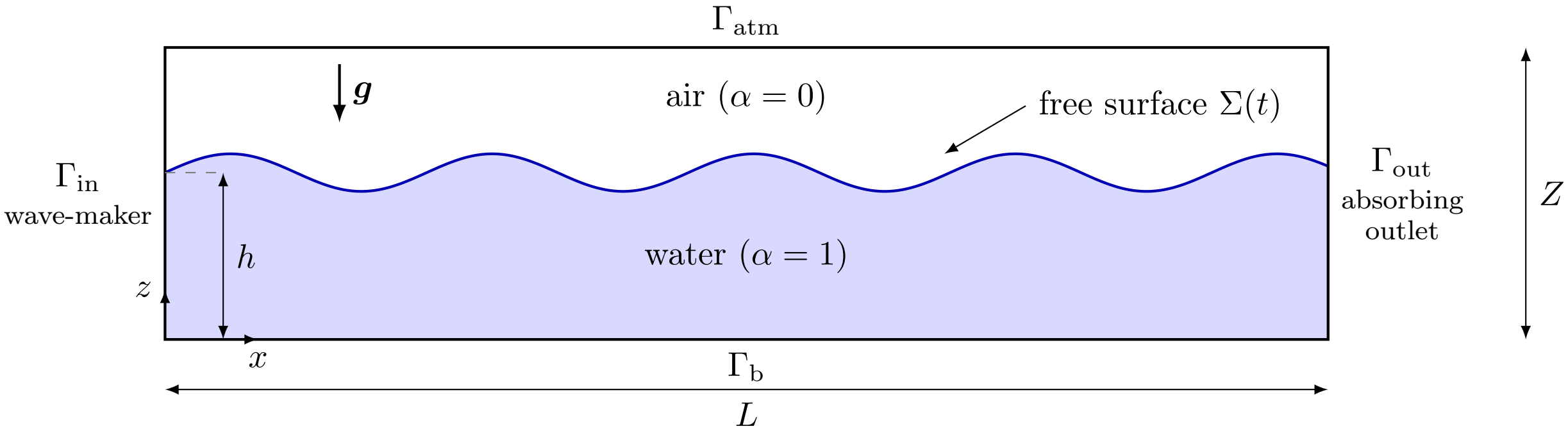
\begin{figure}[ht!]
\centering
\begin{tikzpicture}[x=0.6cm,y=4.3cm,>=latex,font=\small]
  % water
  \fill[blue!15] (0,0) -- plot[domain=0:20,samples=200,smooth] (\x,{0.4+0.045*sin(deg(2*pi*\x/4.5))}) -- (20,0) -- cycle;
  % free surface
  \draw[blue!70!black,thick] plot[domain=0:20,samples=200,smooth] (\x,{0.4+0.045*sin(deg(2*pi*\x/4.5))});
  % boundary
  \draw[thick] (0,0) rectangle (20,0.7);
  % patch labels
  \node[left,align=center]  at (0,0.35)  {$\Gin$\\[-1pt]{\scriptsize wave-maker}};
  \node[right,align=center] at (20,0.35) {$\Gout$\\[-1pt]{\scriptsize absorbing}\\[-3pt]{\scriptsize outlet}};
  \node[below] at (10,0)    {$\Gb$};
  \node[above] at (10,0.7)  {$\Gatm$};
  % phases
  \node at (10,0.2)  {water ($\alpha=1$)};
  \node at (10,0.58) {air ($\alpha=0$)};
  % free surface label
  \draw[<-] (13.4,0.445) -- (14.8,0.56) node[right] {free surface $\Sigma(t)$};
  % dimensions
  \draw[<->] (0,-0.12) -- node[below] {$L$} (20,-0.12);
  \draw[<->] (23.4,0) -- node[right] {$Z$} (23.4,0.7);
  \draw[dashed,gray] (0,0.4) -- (1.0,0.4);
  \draw[<->] (1.0,0) -- node[right] {$h$} (1.0,0.4);
  % axes and gravity
  \draw[->] (0,0) -- (1.6,0) node[below] {$x$};
  \draw[->] (0,0) -- (0,0.12) node[left] {$z$};
  \draw[->,thick] (3,0.66) -- node[right] {$\gv$} (3,0.52);
\end{tikzpicture}
\caption{Test case \ref{sec:testcase2D}: Computational domain and boundary patches. $\GD=\Gin\cup\Gb\cup\Gout$ and $\GN=\Gatm$.}
\label{fig:domain-2d}
\end{figure}

\begin{itemize}
\item \emph{Velocity on $\Gin$, $\Gb$ and $\Gout$.} It is the Dirichlet condition \eqref{eq:bc-D}. The absorbing datum on $\Gout$ depends on the solution through $\eta_M$; this dependence is not modelled explicitly in the reduced model, and its effect is included in the inferred operators.
\item \emph{Volume fraction.} In the finite volume method, the condition $\partial_{\n}\alpha=0$ takes the boundary value of $\alpha$ from the adjacent cell, i.e.\ it prescribes no datum, as in \eqref{eq:bc-alpha} on $\Gamma^+(t)$. Hence, on $\Gatm$ the FOM imposes $\alpha=0$ where the flow enters and no datum where it leaves, which is \eqref{eq:bc-alpha} with $\alpha_D=0$. On $\Gb$, $\uu\cdot\n=0$ and the condition plays no role. On $\Gout$, where the flow enters the domain the boundary value is taken from inside the domain. On $\Gin$, $\alpha$ is imposed on the whole patch.
\item \emph{Velocity on $\Gatm$.} Where the flow leaves the domain, the conditions $\partial_{\n}\uu=\bm 0$ and $\prgh=0$ correspond to the traction-free condition \eqref{eq:bc-atm}, up to a viscous term that is negligible in the air. Where the flow enters, $\uu=\bm 0$ is a backflow treatment of the solver.
\item \emph{Pressure.} The conditions $\partial_{\n}\prgh=0$ on $\Gin$, $\Gb$ and $\Gout$ are required by the pressure equation of the solver; they are not boundary conditions of \eqref{eq:strong}, in which the velocity is prescribed on these patches.
\end{itemize}
For clarity, Figure~\ref{fig:domain-2d} sketches the computational domain together with the boundary patches on which the boundary conditions are imposed.

\subsubsection{Full order model}\label{sec:fom-olaflow}
The snapshots are computed, as we have mentioned before, with olaFlow, a cell-centred finite volume solver for \eqref{eq:strong} built on OpenFOAM, with the settings of Table~\ref{tab:solver}. The momentum and continuity equations are coupled with the PIMPLE algorithm \cite{PatankarSpalding1972}, in which the pressure is obtained from a pressure equation that enforces the discrete continuity equation on the face fluxes, and the transport equation is solved with the MULES algorithm \cite{DeshpandeEtAl2012}, which adds the interface-compression term $\nabla\cdot(\uu_c\,\alpha(1-\alpha))$, with $\uu_c$ an artificial compression velocity, to limit the smearing of the interface. The fields are piecewise constant on the mesh, so that the $L^2$ inner products of Section~\ref{sec:pod} are computed as $(f,g)=\sum_K|K|\,f_Kg_K$, where $f_K$ is the value of $f$ in the cell $K$ of area $|K|$.

Two features of the FOM are not represented in the reduced model of Section~\ref{sec:ident-models}, and their effect is only accounted for approximately by the inferred operators. First, the discrete equations contain numerical terms that are not products of the unknowns: the interface-compression term, the limiters of MULES and of the convection schemes, and the pressure equation, whose coefficients depend on $1/\rho(\alpha)$. Second, the discrete continuity equation is satisfied exactly by the face fluxes, but only approximately by the cell-centred velocities stored as snapshots; hence the velocity modes are only approximately divergence-free, and the pressure term $(\prgh,\nabla\cdot\bpsi_i)$ in the projected momentum equation does not vanish exactly, as we recalled in Remark \ref{remark:divmodes}.

\begin{table}[ht!]
\centering\small
\renewcommand{\arraystretch}{1.2}
\begin{tabular}{@{}p{5.2cm}p{9cm}@{}}
\toprule
Setting & Value\\
\midrule
Mesh & $500\times70=35\,000$ cells\\
Simulated time & $[0,16]$\,s\\
Time step & adaptive, $\Delta t\in[10^{-3},2.5\cdot10^{-2}]$\\
Maximum Courant number & $0.5$\\
Turbulence model & laminar\\
Pressure--velocity coupling & PIMPLE\\
Interface compression coefficient (\texttt{cAlpha}) & $1$\\
Convection schemes & Classical\\
Fluid properties & Constant $\rho_w$, $\rho_a$, $\mu_w$, $\mu_a$\\
\bottomrule
\end{tabular}
\caption{Test case \ref{sec:testcase2D}: Settings of the FOM (olaFlow).}
\label{tab:solver}
\end{table}

\subsubsection{Reduced order models}
For the ROM, we have considered two parameters: the physical parameter $\lambda$ and the time parameter $t$. We take 4 samples for the physical parameter in a uniform partition of $\Lambda=[0.06,0.12]m$ and we collect 400 snapshots in the time interval $[10,14]s$, corresponding to $\Delta t=10^{-2},$ which it is also the time step of the ROM. We have decided this time interval because the wave has reached the end of the domain. To sum up, we have collected $\Nsnap=1600$ snapshots.

\begin{figure}[ht!]
\centering
\includegraphics[width=0.48\textwidth]{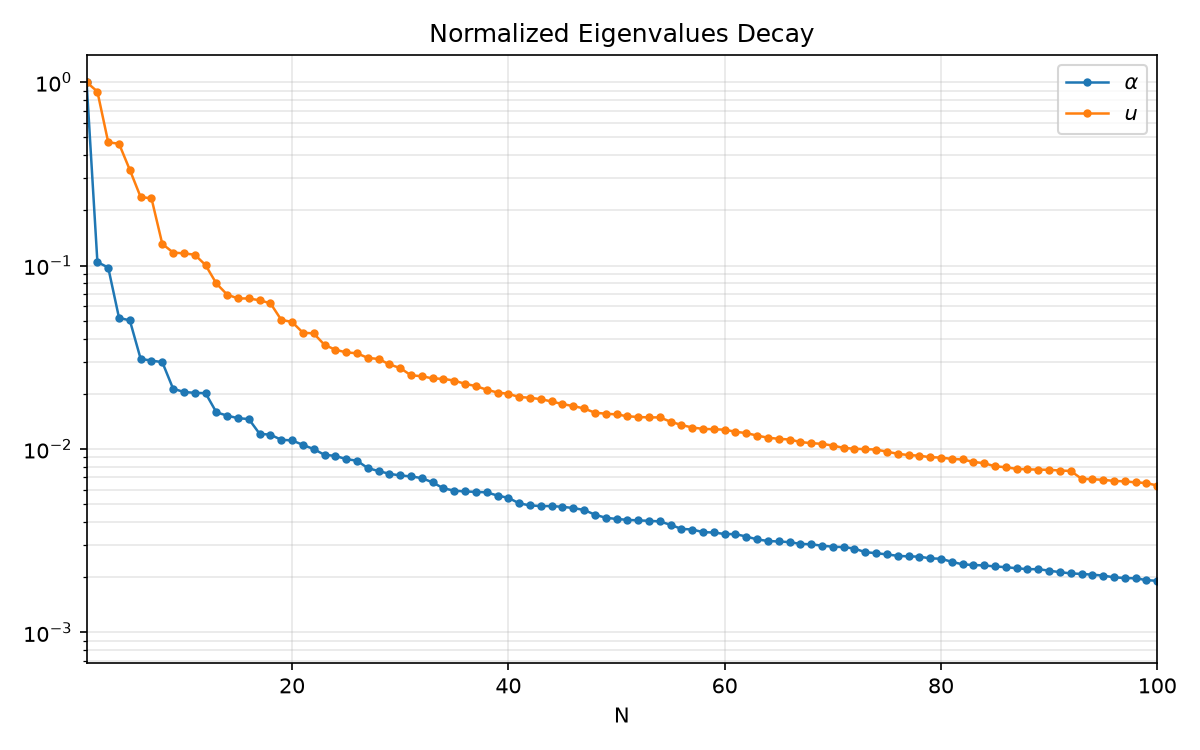}\hfill
\includegraphics[width=0.48\textwidth]{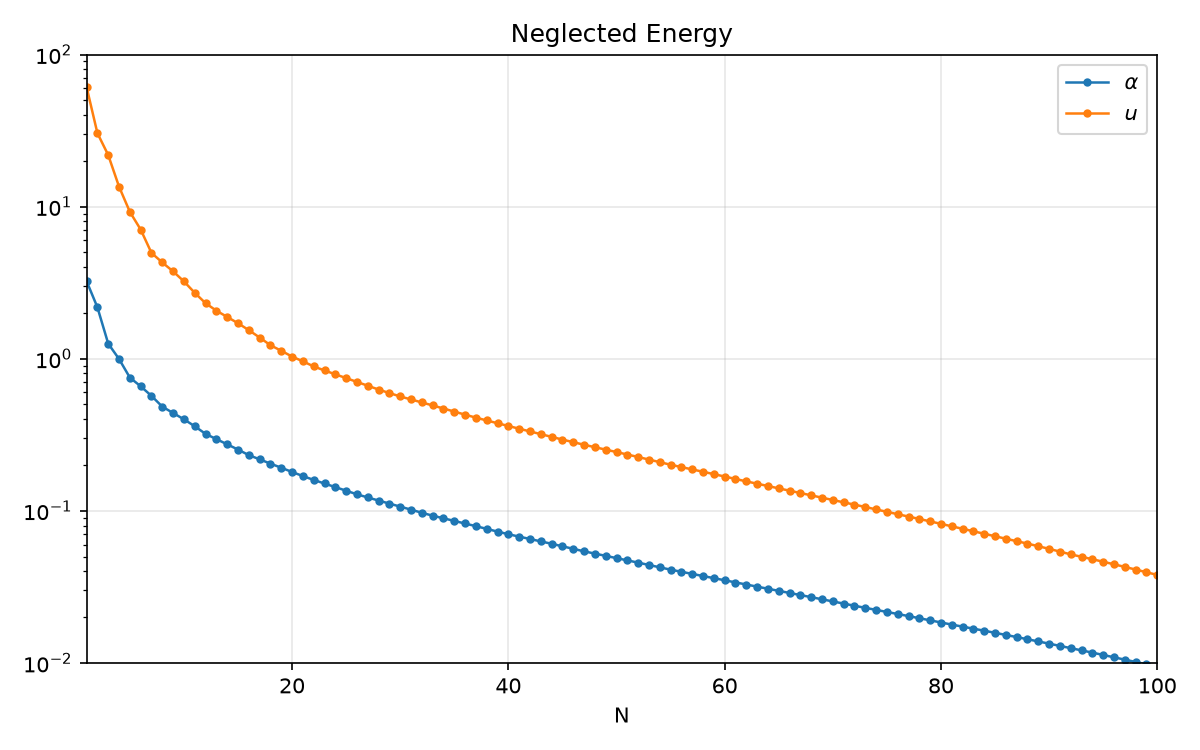}
\caption{Test case \ref{sec:testcase2D}: Decay of the normalized POD eigenvalues (left) and neglected energy (right) for each field $\alpha$ and $\uu$.}
\label{fig:pod-eig}
\end{figure}

Once we have the snapshots, we compute the POD basis using the scalar product defined in the previous Section. In Figure~\ref{fig:pod-eig}, we show the decay of the 100 first normalized eigenvalues (left) and the percentage of neglected energy (right) computed by $100-100\big(\sum_{k=1}^N\sigma_k\big)/\big(\sum_{k=1}^{\Nsnap}\sigma_k\big)$, where $\sigma_k$ are the corresponding eigenvalues. We can note in Figure~\ref{fig:pod-eig} that with 60 modes we neglect less than $1\%$ for each field.

\begin{figure}[ht!]
\centering
\includegraphics[width=0.48\textwidth]{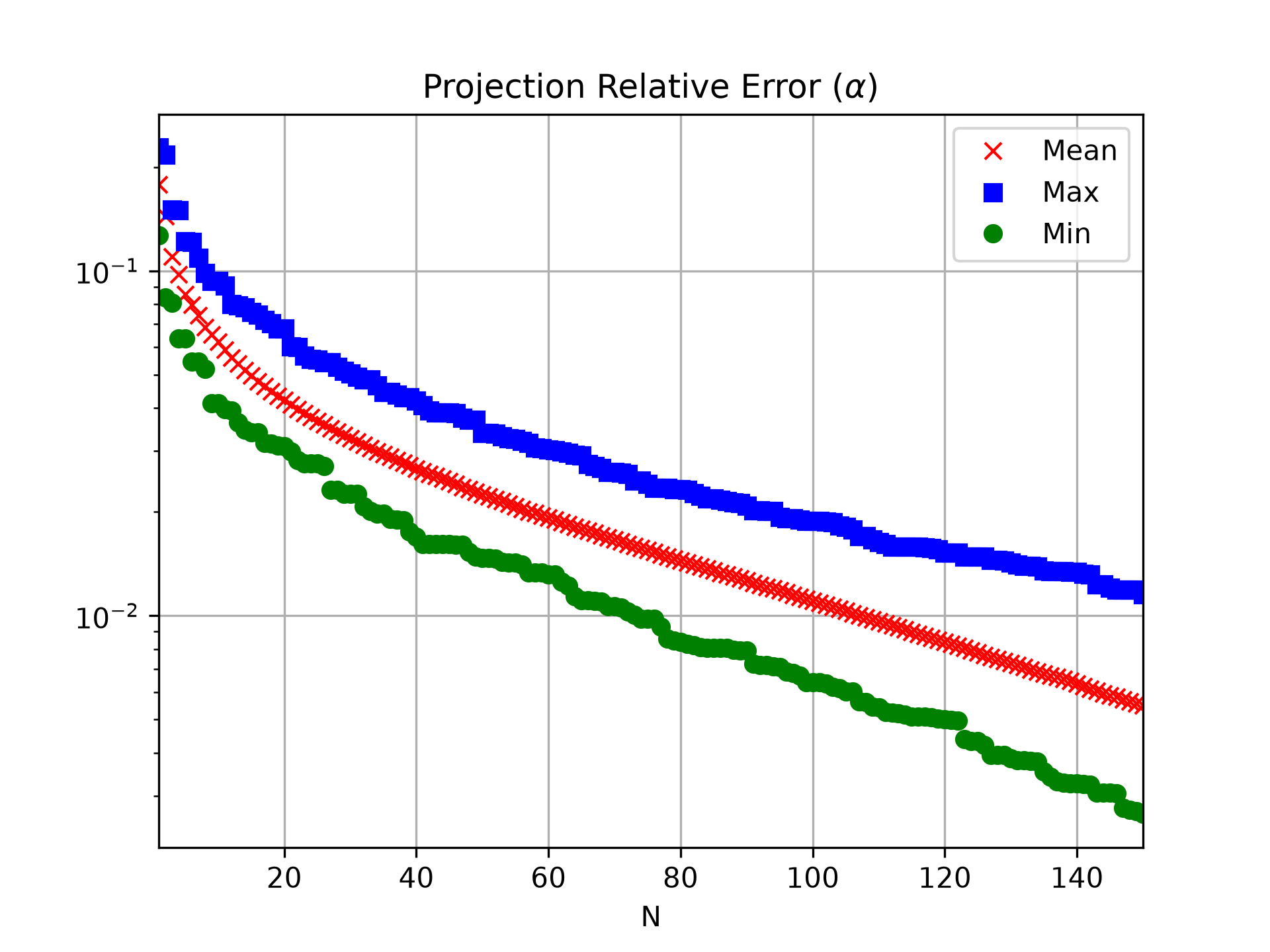}\hfill
\includegraphics[width=0.48\textwidth]{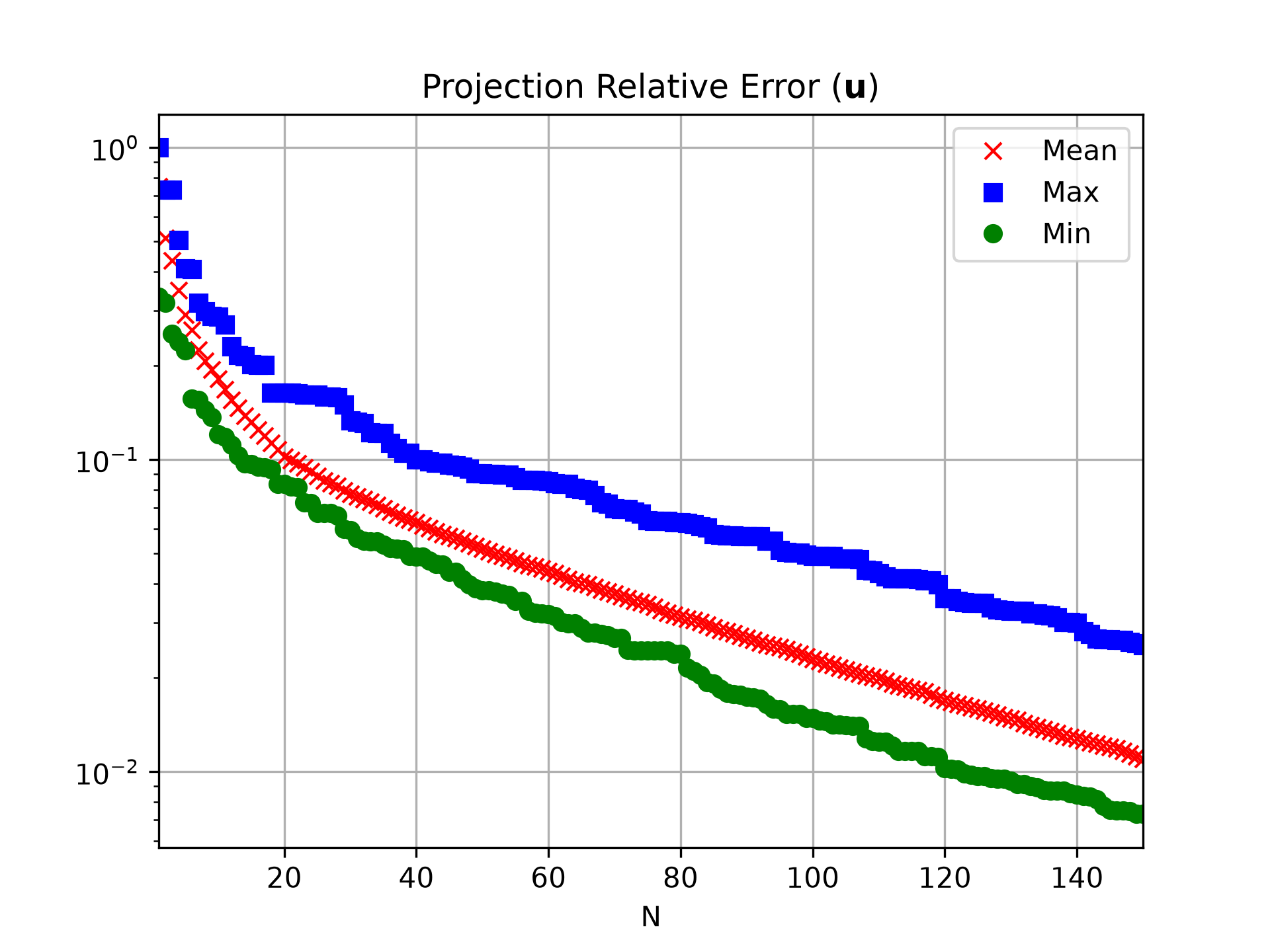}
\caption{Test case \ref{sec:testcase2D}: Maximum, mean and minimum relative error between FOM and POD projection of $\alpha$ (left) and $\mathbf{u}$(right) depending on the number of POD modes.}
\label{fig:pod-err}
\end{figure}

Moreover, we have plotted in Figure~\ref{fig:pod-err} the maximum, mean and minimum relative error between the FOM and the POD projection depending on the number of POD modes for $\alpha$ (left) and $\uu$ (right). We show only the first 150 modes in order to see the decay of the errors.

Once we have applied the POD procedure, we can obtain the POD coefficients to compute the terms of the OpInf ROM introduced in Section~\ref{sec:ident}. The regularisation weights of Table \ref{tab:features} are $\omega_S = 10^{-6}$ and $\omega_Q = 10^{-5}$ for the transport equation \eqref{eq:C1}, and $\omega_S = \omega_{\rm lin} = 10^{-6}$ and $\omega_{\rm nl} = 10^{-4}$ for the momentum equation \eqref{eq:C2}. The same values are used
for all the numbers of modes and in both test cases.
 We are going to evaluate the ROM in two different scenarios:
\begin{itemize}
\item ROM interpolation for the physical value, i.e., we evaluate the ROM for $\lambda=0.09m$ which lies inside $\Lambda$ but it is not a training value. However, for the time interval, we are going to evaluate it on the training time interval $[10,14]s$.
\item ROM extrapolation in time. For the time extrapolation, we have used the data in the interval $[10,14]s$ to train the model and evaluate the ROM in the time interval $[10,16]$ for some of the training physical values.
\end{itemize}

\begin{figure}[ht!]
\centering
\includegraphics[width=0.48\textwidth]{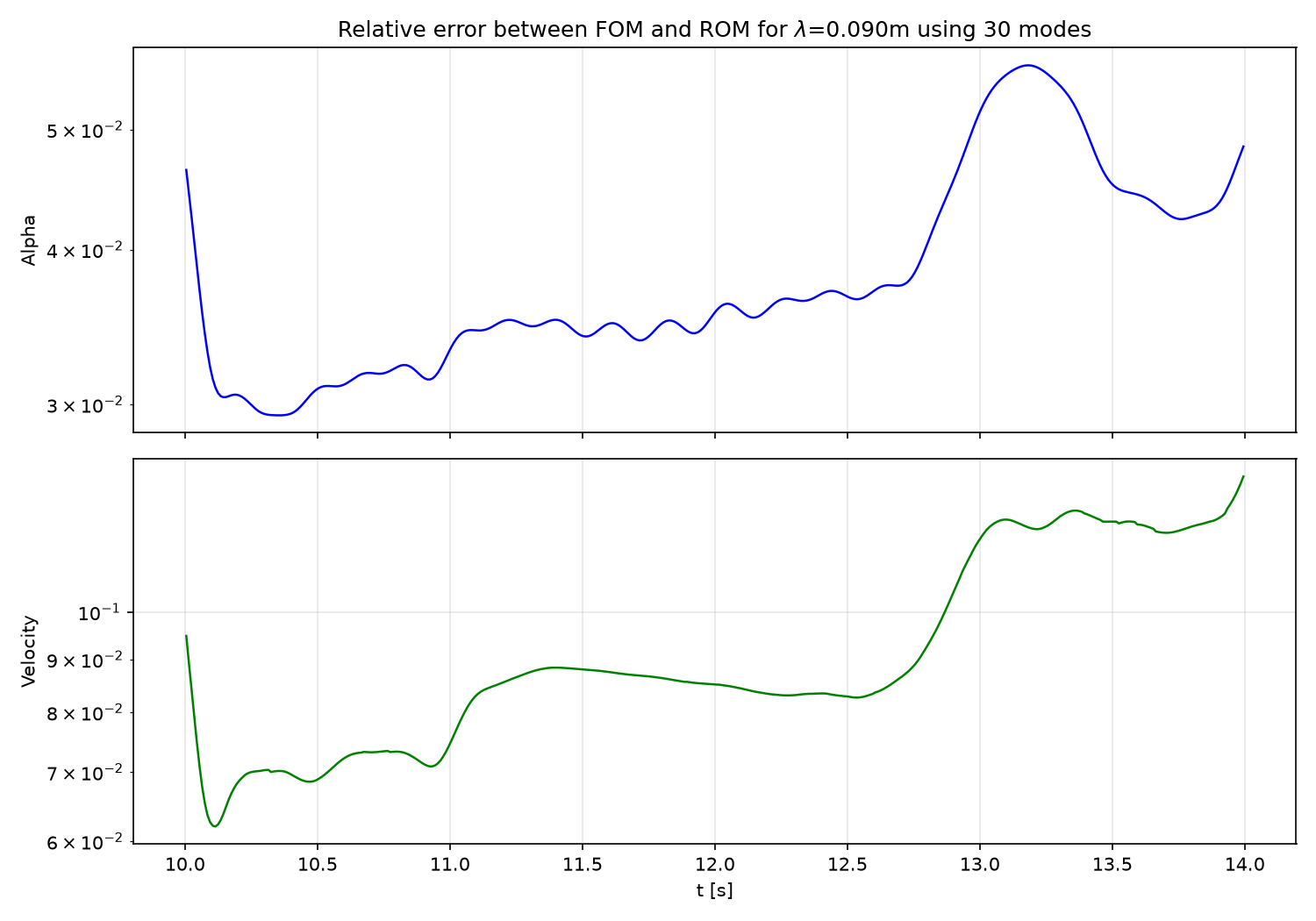}\hfill
\includegraphics[width=0.48\textwidth]{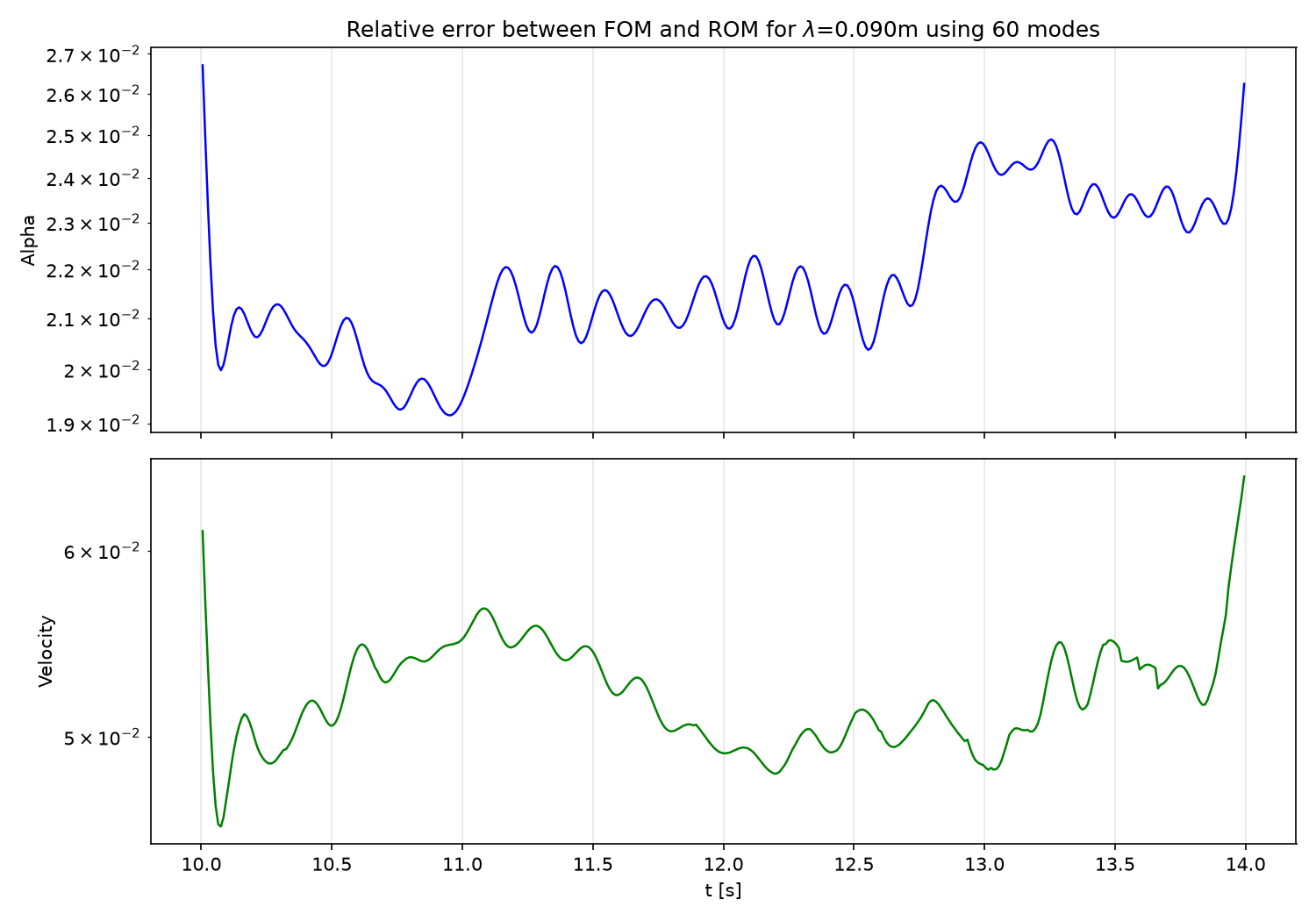}
\caption{Test case \ref{sec:testcase2D}: Relative error between FOM and ROM for $\alpha$ (top) and $\uu$ (bottom), over the whole evaluated time interval, for $\lambda=0.09$m using 30 modes (left) and 60 modes (right) for each field.}
\label{fig:rel-err}
\end{figure}

First, Figure~\ref{fig:rel-err} shows the relative error between the FOM and the ROM for both $\alpha$ (top) and $\uu$ (bottom) for $\lambda=0.09m$, over the whole evaluated time interval $[10,14]$s, for $N_\alpha=N_u=30$ (left) and $N_\alpha=N_u=60$ (right).

Figure~\ref{fig:rel-err} shows that, with $N_\alpha=N_u=60$, the relative error of the ROM remains between 2\% and 3\% for $\alpha$ and between 4\% and 7\% for $\uu$ over the whole interval, which is of the same order as the error of the POD projection with the same number of modes (Figure~\ref{fig:pod-err}): the inference of the reduced operators adds little error to the truncation of the POD basis. With $N_\alpha=N_u=30$, the ROM is accurate until $t\approx12.5$\,s, but then deviates from the FOM, with errors up to 5\% for $\alpha$ and 13\% for $\uu$.

\begin{figure}[ht!]
\centering
\includegraphics[width=0.48\textwidth]{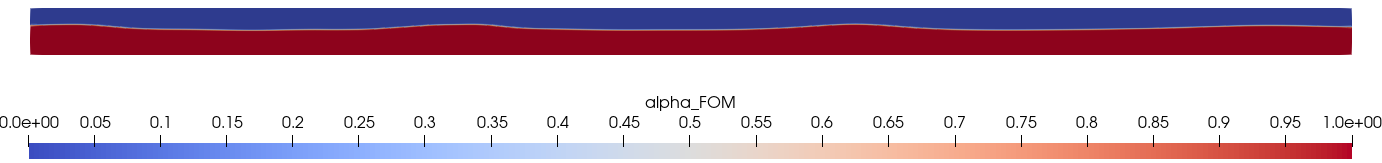}\hfill
\includegraphics[width=0.48\textwidth]{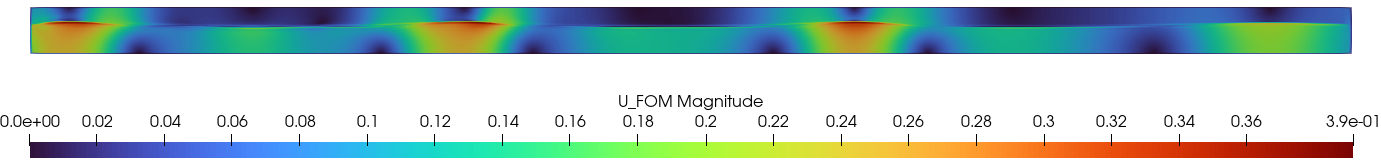}\\[2pt]
\includegraphics[width=0.48\textwidth]{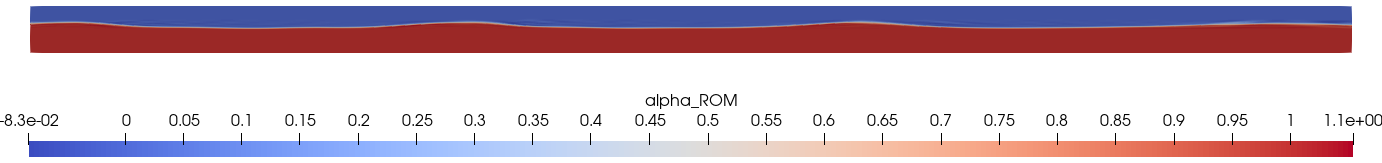}\hfill
\includegraphics[width=0.48\textwidth]{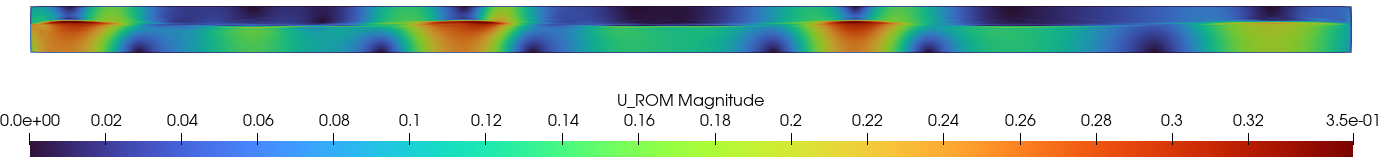}\\[2pt]
\includegraphics[width=0.48\textwidth]{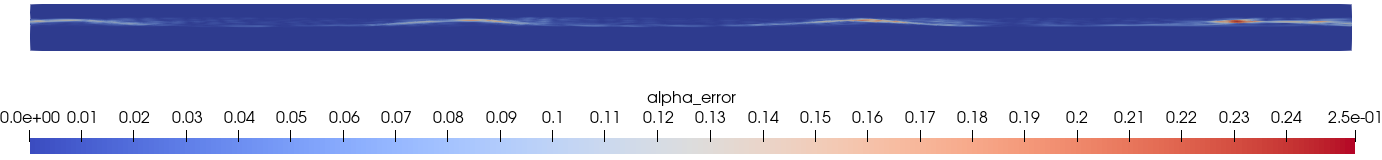}\hfill
\includegraphics[width=0.48\textwidth]{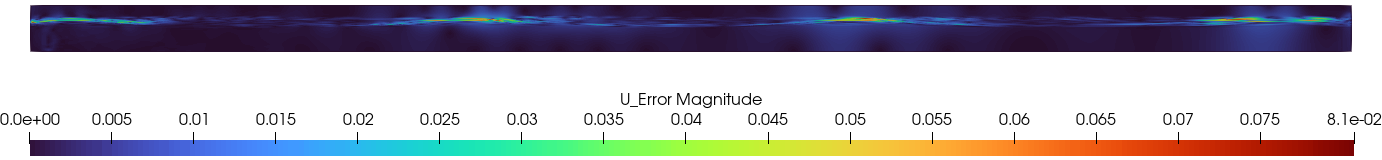}
\caption{Test case \ref{sec:testcase2D}: $\alpha$ (left) and velocity magnitude $|\uu|$ (right) and for $\lambda=0.09$m at  $t=14$\,s, computed with $N_\alpha=N_u=60$ modes: FOM (top), ROM (middle) and absolute error(bottom).}
\label{fig:velmagalpha}
\end{figure}

Figure~\ref{fig:velmagalpha} compares the  $\alpha$ (left) and velocity magnitude (right) computed by the FOM and the ROM with 60 modes at $t=14$s. The ROM reproduces the wave pattern along the whole flume. The absolute error is small in most of the domain and concentrates in a thin region around the free surface, where the velocity gradients are larger and the interface position is most sensitive.

\begin{figure}[ht!]
\centering
\includegraphics[width=0.48\textwidth]{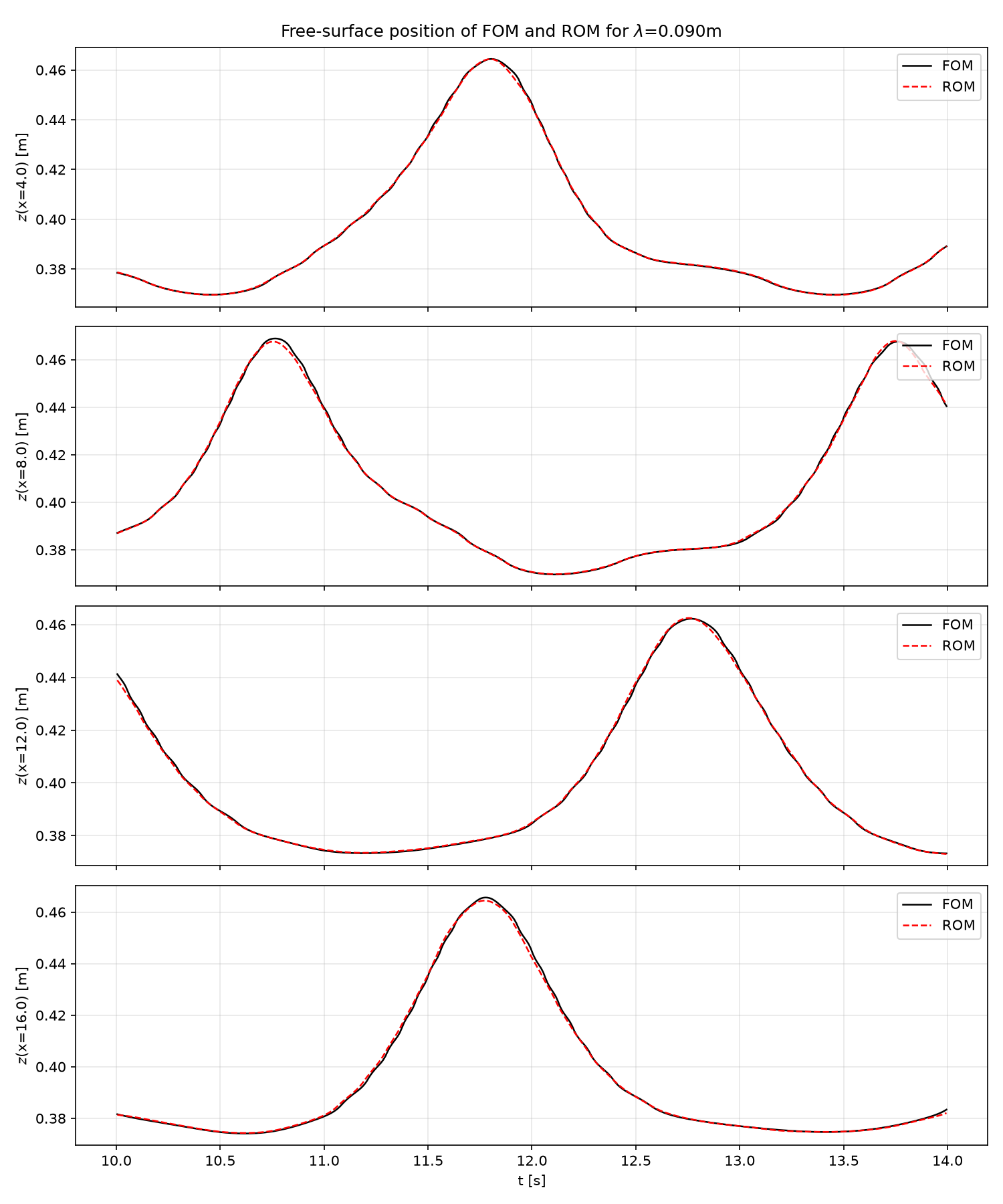}\hfill
\includegraphics[width=0.48\textwidth]{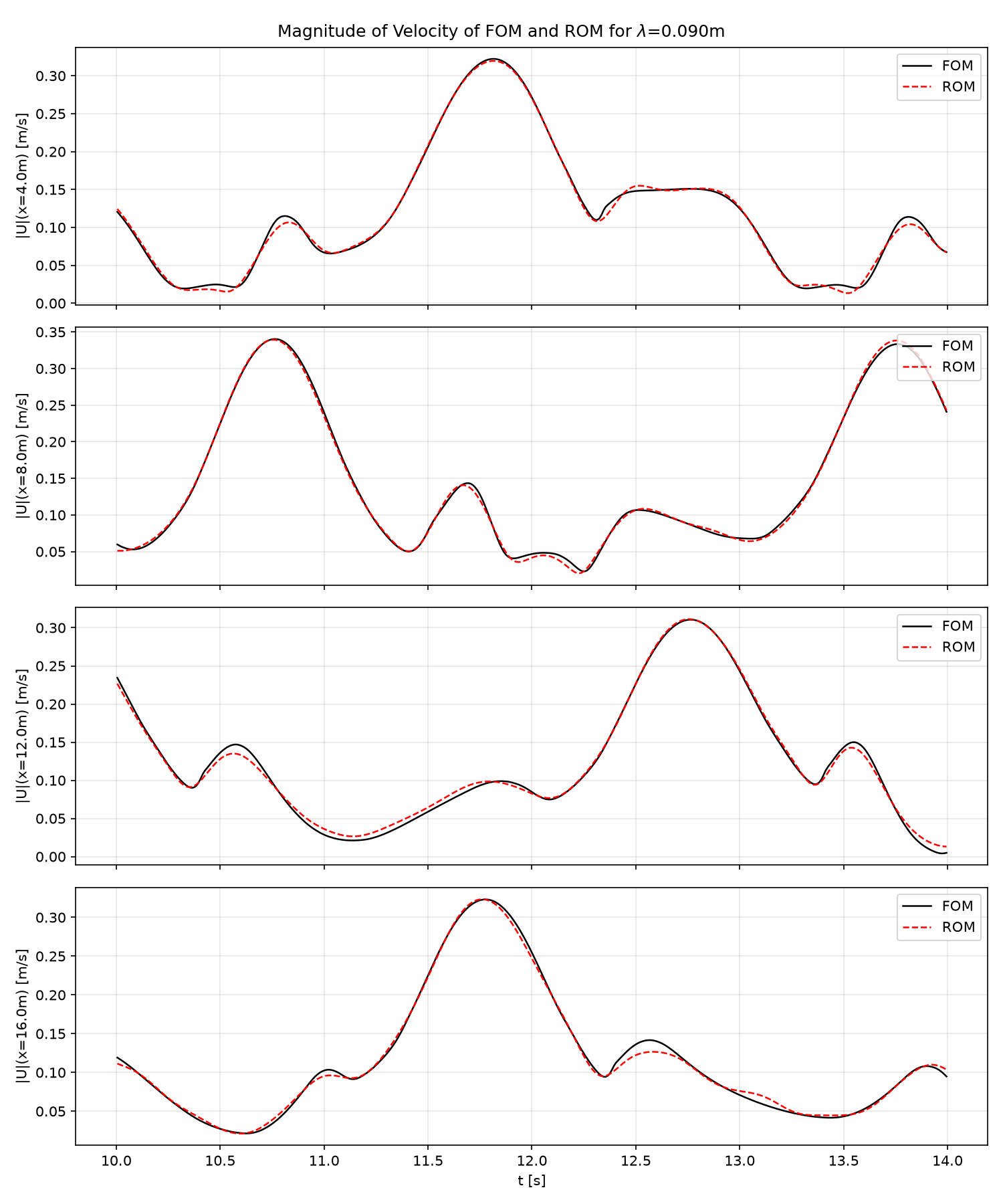}
\caption{Test case \ref{sec:testcase2D}: Free-surface position (left) and velocity magnitude (right) of the FOM and the ROM at the probes $x=4$, 8, 12 and 16\,m (top to bottom) for $\lambda=0.09$\,m, using 60 POD modes.}
\label{fig:probes}
\end{figure}

To better appreciate these results, in Figure \ref{fig:probes} we compare the FOM and the ROM at four probes along the flume, at $x=4$, 8, 12 and 16\,m: we show the free-surface position, i.e. the height $z$ where $\alpha = 1/2$ (left), and the velocity magnitude $|\uu|=\sqrt{u_x^2+u_z^2}$ at $z=0.4$\,m (right), for $N_\alpha=N_u=60.$ We can appreciate that with 60 modes, the ROM and the FOM are almost indistinguishable over the whole interval, both for the free surface and for the velocity.

To quantify the ROM accuracy globally, over the whole domain and the whole time interval, and to assess its dependence on the number of modes, we now consider the relative $\ell^2(L^2)$ errors of the ROM and of the POD projection. For a field $f\in\{\alpha,\uu\}$, we define the relative $\ell^2(L^2)$ errors of the ROM and of the POD projection over the time instants $\{t_n\}_{n=0}^{N_t}$ as
\begin{equation}\label{eq:rel-err}
e_{\rm ROM}=\left(\frac{\sum_{n=0}^{N_t}\|f(\cdot,t_n)-f_r(\cdot,t_n)\|^2_{L^2(\Omega)}}{\sum_{n=0}^{N_t}\|f(\cdot,t_n)\|^2_{L^2(\Omega)}}\right)^{1/2},\qquad
e_{\rm POD}=\left(\frac{\sum_{n=0}^{N_t}\|f(\cdot,t_n)-\Pi_N f(\cdot,t_n)\|^2_{L^2(\Omega)}}{\sum_{n=0}^{N_t}\|f(\cdot,t_n)\|^2_{L^2(\Omega)}}\right)^{1/2},
\end{equation}
where $f$ is the FOM solution, $f_r$ the ROM solution and $\Pi_N f$ the $L^2$-orthogonal projection of $f$ onto the first $N$ POD modes.

\begin{figure}[ht!]
    \centering
    \includegraphics[width=\linewidth]{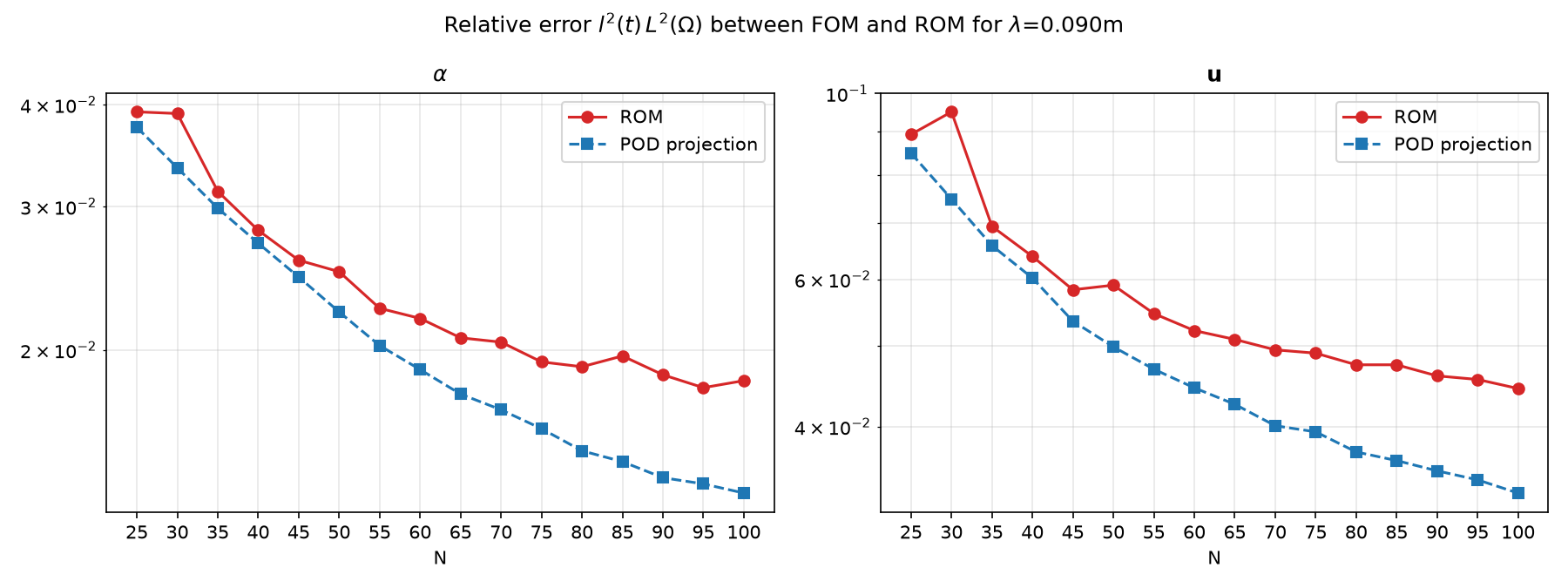}
    \caption{Test case \ref{sec:testcase2D}: Relative $\ell^2(L^2)$ errors between the FOM and ROM for $\alpha$ and $\uu$ depending on the number of POD modes for $\lambda = 0.09m$. }
    \label{fig:l2l2error}
\end{figure}

Figure~\ref{fig:l2l2error} shows the  relative $\ell^2(L^2)$ errors \eqref{eq:rel-err} of the ROM for $\alpha$ and $\uu$ depending on the number of POD modes, together with the corresponding POD projection errors.

Since $\Pi_N f(\cdot,t_n)$ is the best approximation, the projection error is a lower bound for the error of the ROM. The ROM errors follow the projection errors as $N$ increases, which shows that the inference of the reduced operators adds little error to the truncation of the POD basis. However, while the projection error keeps decreasing as the number of modes increases, the ROM error stagnates for large numbers of modes.

Moreover, to assess the computational improvement of the ROM, Table~\ref{tab:cpu} shows the CPU time and the speed-up of the ROM with respect to the FOM for $\lambda=0.09$m in the time interval $[10,14]$\,s, for different numbers of modes.

\begin{table}[ht!]
\centering
\begin{tabular}{lll}
\hline
& CPU time & Speed Up\\
\hline
Full Order Model (FOM) & 335.4s & 1\\
\hline
OpInf ROM ($N_\alpha=N_u=30$) & 0.08s & 4192\\
\hline
OpInf ROM ($N_\alpha=N_u=60$) & 0.94s & 356\\
\hline
\end{tabular}
\caption{Test case \ref{sec:testcase2D}: CPU time (s) and Speed Up between FOM and ROM for $\lambda=0.09m$ in the time interval $[10,14]s$ for 30 and 60 modes for each field.}
\label{tab:cpu}
\end{table}

\begin{figure}[ht!]
\centering
\includegraphics[width=0.48\textwidth]{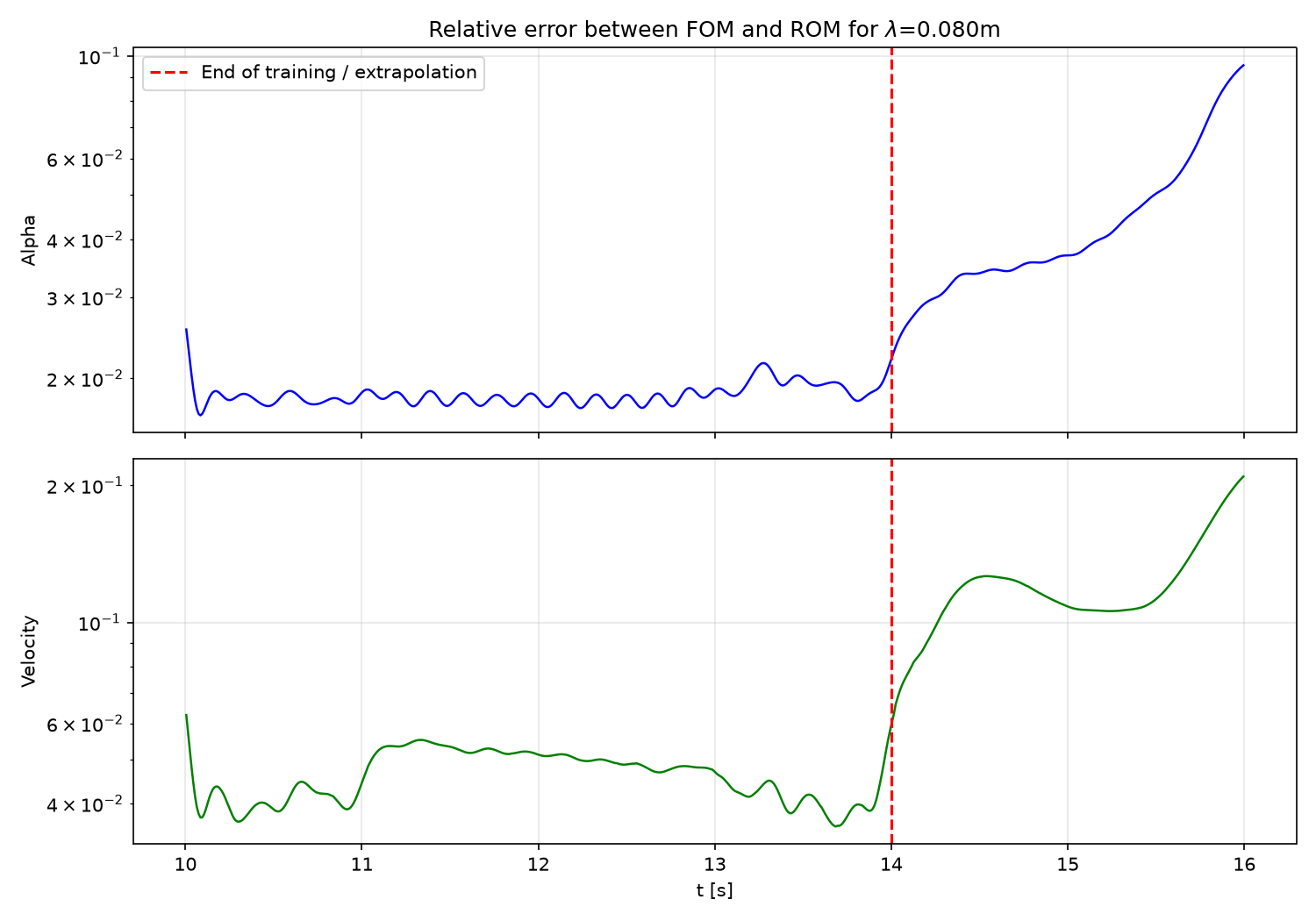}\hfill
\includegraphics[width=0.48\textwidth]{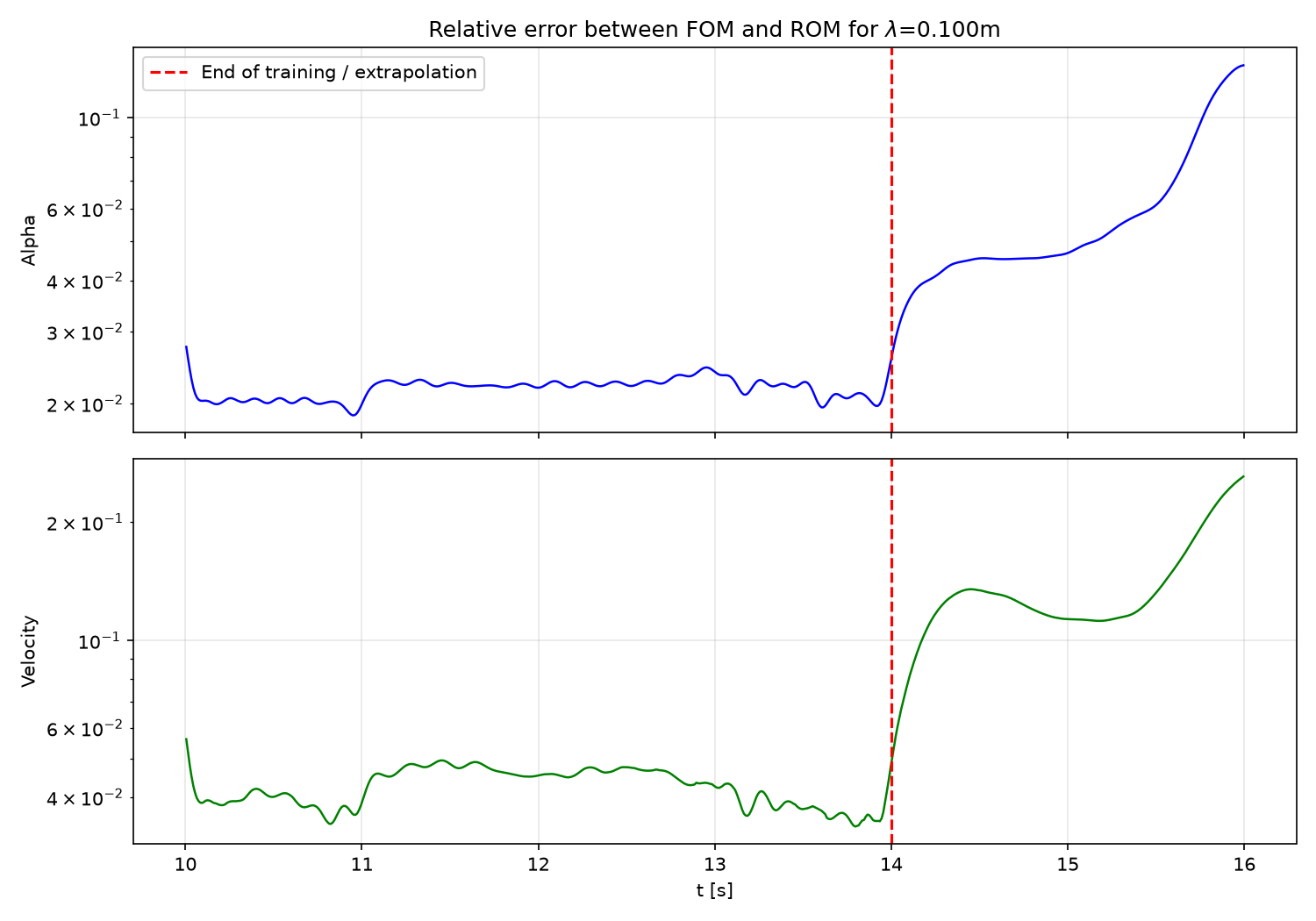}
\caption{Test case \ref{sec:testcase2D}: Relative error between FOM and ROM for $\alpha$ (top) and $\uu$ (bottom) for $\lambda=0.08m$ (left) and $0.10m$ (right) using 60 modes for each field in the time interval $[10,16]s$.}
\label{fig:extrap}
\end{figure}

Finally, we want to evaluate the ROM in an extrapolation regime but using the values of the physical parameter used for training. For this reason, we show in Figure~\ref{fig:extrap} the relative error of $\uu$ and $\alpha$ using $N_\alpha=N_u=60$ for $\lambda=0.08m$ and $0.10m$ in the time interval $[10,16]s$.

Outside the training interval (Figure~\ref{fig:extrap}), the error grows with time: after 2\,s of extrapolation it reaches about 0.1 for $\alpha$ and 0.2 for $\uu$. This growth is expected, since the inferred operators have only been trained on $[10,14]$\,s, and the source terms $\lambda S_i$ are constant, whereas the boundary forcing is periodic in time.

% =====================================================================
% 3D section. Include it in ROM_FVM_olaFlow.tex with \input{section_3D}
% just before the Conclusion. Figures in Figures/3DPileTank/.
% \note{...} (red): to be filled in or checked.
% =====================================================================

\subsection{Three-dimensional test: wave diffraction around a square pile}\label{sec:3d}

The second test case is an extension of the previous Test \ref{sec:testcase2D} for a complex flow in a $3D$ configuration. We have considered a $3D$ wave tank in which a vertical pile of square cross-section is placed in the path of the incident waves. Compared with the Test ~\ref{sec:testcase2D}, the flow is fully three-dimensional: the waves are reflected and diffracted by the pile, which causes a disturbance right behind it. This configuration is therefore a more demanding test for the reduced model.

% ---------------------------------------------------------------------
\subsubsection{Configuration for the FOM}\label{sec:3d-setup}
% ---------------------------------------------------------------------
The tank is the box $(0,L)\times(0,W)\times(0,Z)$, with $L=20$\,m, $W=1.5$\,m and $Z=0.7$\,m, and the still water depth is $h=0.4$\,m. A vertical pile with a square cross-section of side $D_p=0.5$\,m, occupying $(7.5,8)\times(0.5,1)$\,m in the horizontal plane, crosses the whole height of the tank. With respect to the test case of Section~\ref{sec:testcase2D}, the boundary contains two new patches, the lateral walls $\Gamma_{\rm s}$ ($y=0$ and $y=W$) and the faces of the pile $\Gamma_{\rm p}$, whose boundary conditions are given in Table~\ref{tab:bc-3d}; a slip condition is used on the lateral walls to avoid the development of boundary layers. On the other patches, the conditions are those of Table~\ref{tab:bc}.

\begin{table}[ht!]
\centering\small
\renewcommand{\arraystretch}{1.3}
\begin{tabular}{@{}llll@{}}
\toprule
Patch & $\alpha$ & $\uu$ & $\prgh$\\
\midrule
$\Gamma_{\rm s}$ & $\partial_{\n}\alpha=0$ & $\uu\cdot\n=0$, zero tangential stress (slip) & $\partial_{\n}\prgh=0$\\
$\Gamma_{\rm p}$ & $\partial_{\n}\alpha=0$ & $\uu=\bm 0$ & $\partial_{\n}\prgh=0$\\
\bottomrule
\end{tabular}
\caption{Test case \ref{sec:3d}: Boundary conditions on the new patches of the 3D test case: lateral walls $\Gamma_{\rm s}$ and pile $\Gamma_{\rm p}$.}
\label{tab:bc-3d}
\end{table}

\begin{figure}[ht!]
\centering
\begin{tikzpicture}[scale=0.9,x={(0.6cm,0cm)},y={(0.9cm,0.55cm)},z={(0cm,4.3cm)},>=latex,font=\small]
  \def\L{20}\def\W{1.5}\def\Z{0.7}
  \def\fs(#1){0.4+0.045*sin(deg(2*pi*#1/4.5))}
  % hidden edges of the tank
  \draw[gray,dashed] (0,\W,0) -- (\L,\W,0);
  \draw[gray,dashed] (0,\W,0) -- (0,0,0);
  \draw[gray,dashed] (0,\W,0) -- (0,\W,\Z);
  % water: free surface (top) and front face y=0
  \fill[blue!12] plot[domain=0:\L,samples=150,smooth] (\x,0,{\fs(\x)})
        -- plot[domain=\L:0,samples=150,smooth] (\x,\W,{\fs(\x)}) -- cycle;
  \draw[blue!70!black] plot[domain=0:\L,samples=150,smooth] (\x,\W,{\fs(\x)});
  % pile (x in [7.5,8], y in [0.5,1], full height)
  \fill[gray!45] (7.5,0.5,0) -- (8,0.5,0) -- (8,0.5,\Z) -- (7.5,0.5,\Z) -- cycle;
  \fill[gray!30] (8,0.5,0) -- (8,1,0) -- (8,1,\Z) -- (8,0.5,\Z) -- cycle;
  \fill[gray!20] (7.5,0.5,\Z) -- (8,0.5,\Z) -- (8,1,\Z) -- (7.5,1,\Z) -- cycle;
  \draw (7.5,0.5,0) -- (7.5,0.5,\Z) -- (8,0.5,\Z) -- (8,0.5,0)
        (8,0.5,\Z) -- (8,1,\Z) -- (7.5,1,\Z) -- (7.5,0.5,\Z)
        (8,1,\Z) -- (8,1,0) (8,0.5,0) -- (8,1,0);
  \draw[blue!70!black] plot[domain=7.5:8,samples=20] (\x,0.5,{\fs(\x)})
        plot[domain=0.5:1,samples=5] (8,\x,{\fs(8)});
  % water on the outlet face x=L
  \fill[blue!20,opacity=0.6] (\L,0,0) -- (\L,\W,0) -- (\L,\W,{\fs(\L)}) -- (\L,0,{\fs(\L)}) -- cycle;
  \draw[blue!70!black] (\L,0,{\fs(\L)}) -- (\L,\W,{\fs(\L)});
  % front water face
  \fill[blue!20,opacity=0.6] (0,0,0) -- plot[domain=0:\L,samples=150,smooth] (\x,0,{\fs(\x)}) -- (\L,0,0) -- cycle;
  \draw[blue!70!black,thick] plot[domain=0:\L,samples=150,smooth] (\x,0,{\fs(\x)});
  % visible edges of the tank
  \draw[thick] (0,0,0) -- (\L,0,0) -- (\L,\W,0) -- (\L,\W,\Z) -- (0,\W,\Z) -- (0,0,\Z) -- cycle;
  \draw[thick] (\L,0,0) -- (\L,0,\Z) -- (0,0,\Z) (\L,0,\Z) -- (\L,\W,\Z);
  % patch labels
  \draw[<-] (0,0.75,0.3) -- (-1.6,0,0.3) node[left] {$\Gin$};
  \node        at (\L,0.75,0.22) {$\Gout$};
  \node[below] at (15,0,0)       {$\Gb$};
  \node        at (3,0.75,\Z)    {$\Gatm$};
  \node[font=\scriptsize] at (4.5,0,0.08) {$\Gamma_{\rm s}$};
  \node[font=\scriptsize] at (16,\W,0.6)  {$\Gamma_{\rm s}$};
  \draw[<-] (7.75,0.5,0.62) -- (5.5,0,0.62) node[left] {$\Gamma_{\rm p}$};
  \draw[<-] (11.8,0,{0.4+0.045*sin(deg(2*pi*11.8/4.5))}) -- (12.6,0,0.64) node[right] {free surface $\Sigma(t)$};
  % dimensions
  \draw[<->] (0,-0.75,0) -- node[below] {$L$} (\L,-0.75,0);
  \draw[<->] (\L+0.6,0,-0.04) -- node[below right] {$W$} (\L+0.6,\W,-0.04);
  \draw[<->] (\L+0.6,\W,0) -- node[right] {$Z$} (\L+0.6,\W,\Z);
  % axes (outside the tank)
  \begin{scope}[shift={(-4,0,0)}]
  \draw[->] (0,0,0) -- (1.6,0,0) node[below] {$x$};
  \draw[->] (0,0,0) -- (0,0.6,0) node[above] {$y$};
  \draw[->] (0,0,0) -- (0,0,0.15) node[left] {$z$};
  \end{scope}
\end{tikzpicture}
\caption{Test case \ref{sec:3d}: Computational domain with the square pile and boundary patches.}
\label{fig:domain-3d}
\end{figure}
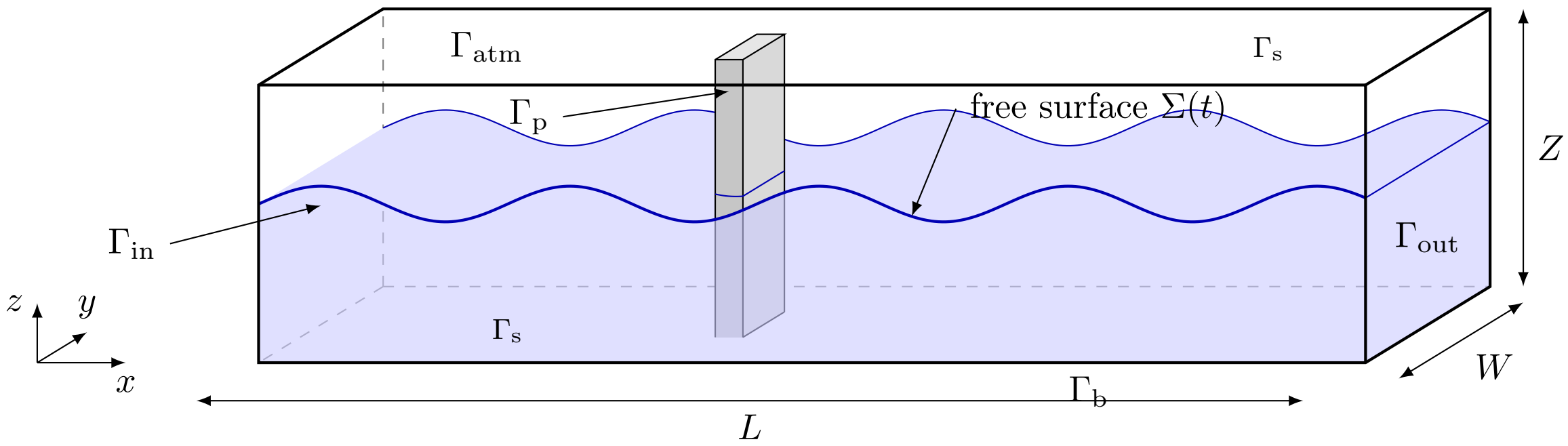

Regular waves of period $T_w=3$\,s are generated at $\Gin$ by third-order Stokes theory, with 25 paddles across the width of the tank and active absorption is applied at the outlet. As in the 2D case, the wave height is the parameter of the reduced model, $\lambda:=H$. The configuration of the tank, with the pile and the boundary patches, is sketched in Figure~\ref{fig:domain-3d}.

% ---------------------------------------------------------------------
% 3D pile tank  (place it in Section \ref{sec:3d-setup})
% ---------------------------------------------------------------------

The FOM solutions are obtained with olaFlow, using the same discretisation schemes as in Section~\ref{sec:fom-olaflow}, with the settings of Table~\ref{tab:solver-3d}. The mesh is a structured hexahedral mesh made of eight blocks surrounding the pile, with $609\,000$ cells; the cells are scaled in the $x$ and $y$ directions so as to refine around the pile, and 70 uniform layers are used in the vertical direction. The computational domain is decomposed into 6 subdomains, and each simulation is run in parallel on 6 processors.

\begin{table}[htbp]
\centering\small
\renewcommand{\arraystretch}{1.2}
\begin{tabular}{@{}p{5.2cm}p{9cm}@{}}
\toprule
Setting & Value\\
\midrule
Mesh & $(220\times40-10\times10)\times70=609\,000$ cells, scaled towards the pile\\
Simulated time & $[0,16]$\,s\\
Time step & adaptive, initial $\Delta t=5\cdot10^{-3}$\,s, $\Delta t\le2.5\cdot10^{-2}$\,s\\
Maximum Courant numbers & $0.5$ (velocity and interface)\\
Turbulence model & laminar\\
Pressure--velocity coupling & PIMPLE\\
Wave generation & Stokes III, $T_w=3$\,s, 25 paddles, normal incidence\\
Active absorption & at the wave-maker and at the outlet\\
Parallel run & 6 processors\\
\bottomrule
\end{tabular}
\caption{Test case \ref{sec:3d}: Settings of the 3D FOM (olaFlow).}
\label{tab:solver-3d}
\end{table}

\subsubsection{Reduced Order Model}

We have also considered a multiparametric ROM setting. For the physical parameter, as we have mentioned before, we take 4 samples  uniformly distributed of $\lambda \in \Lambda=[0.10,0.16]$\,m. For each of them, we take 400 snapshots in the time interval $[10,14]$\,s which implies $\Delta t = 10^{-2}$ and we use it also for ROM. Finally, it gives  $\Nsnap=1600$ snapshots in total. The regularisation weights are those of the previous Section \ref{sec:testcase2D}.

\begin{figure}[ht!]
\centering
\includegraphics[width=0.48\textwidth]{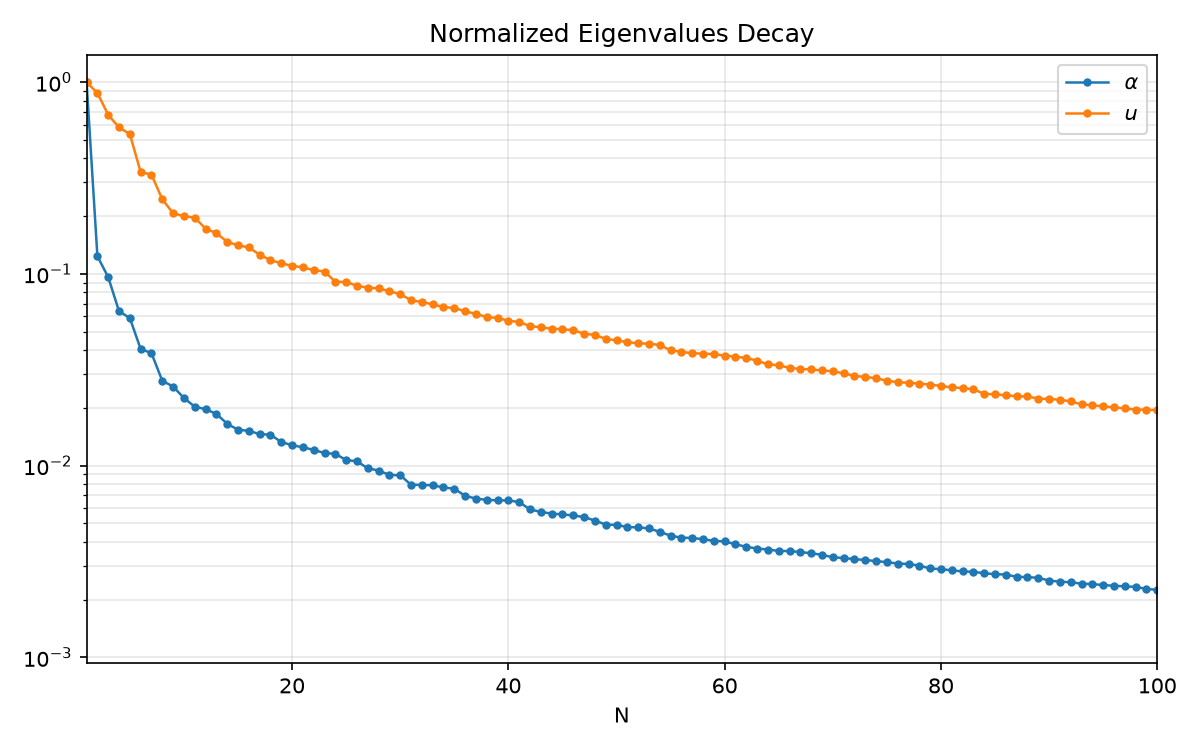}\hfill
\includegraphics[width=0.48\textwidth]{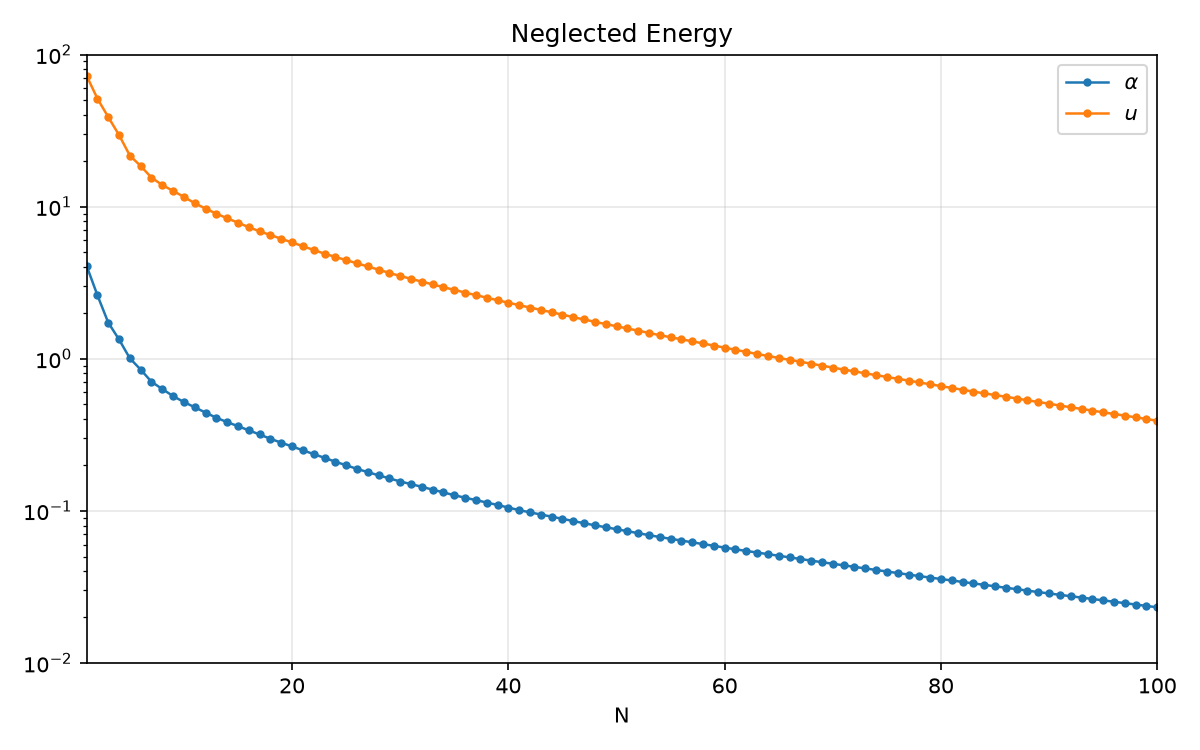}
\caption{Test case \ref{sec:3d}: Decay of the normalised POD eigenvalues (left) and percentage of neglected energy (right) of $\alpha$ and $\uu$.}
\label{fig:3d-pod}
\end{figure}

We plot in Figure \ref{fig:3d-pod} the decay of the normalised POD eigenvalues and the neglected energy defined as in the previous Section \ref{sec:testcase2D}. The eigenvalues decay more slowly than in the previous test, in particular for the velocity: the hundredth normalised eigenvalue of $\uu$ is about $2\cdot10^{-2}$, against about $6\cdot10^{-3}$ in Figure~\ref{fig:pod-eig}. This is due to the richer spatial structure of the flow, which now varies in the three directions around the pile. As a consequence, about 65 velocity modes are needed for the neglected energy to fall below $1\%$, whereas the volume fraction reaches this percentage with very few modes. For this reason, we will evaluate the proposed OpInf--ROM considering $N_\alpha=N_u=30$ and $N_\alpha=N_u=80$ modes, which leave out about $3.6\%$ and $0.65\%$ of the energy of $\uu$, respectively.

\begin{figure}[ht!]
\centering
\includegraphics[width=0.48\textwidth]{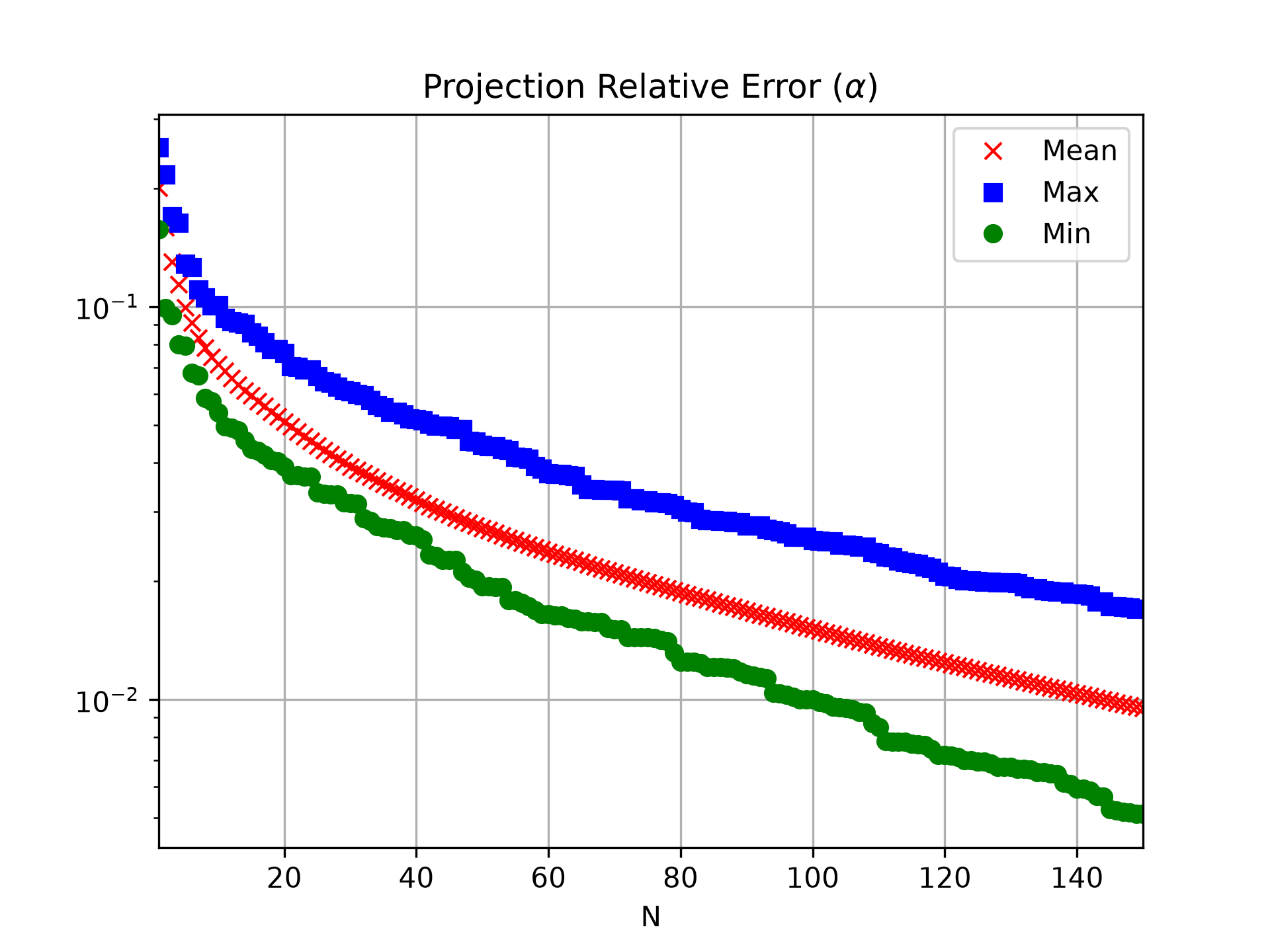}\hfill
\includegraphics[width=0.48\textwidth]{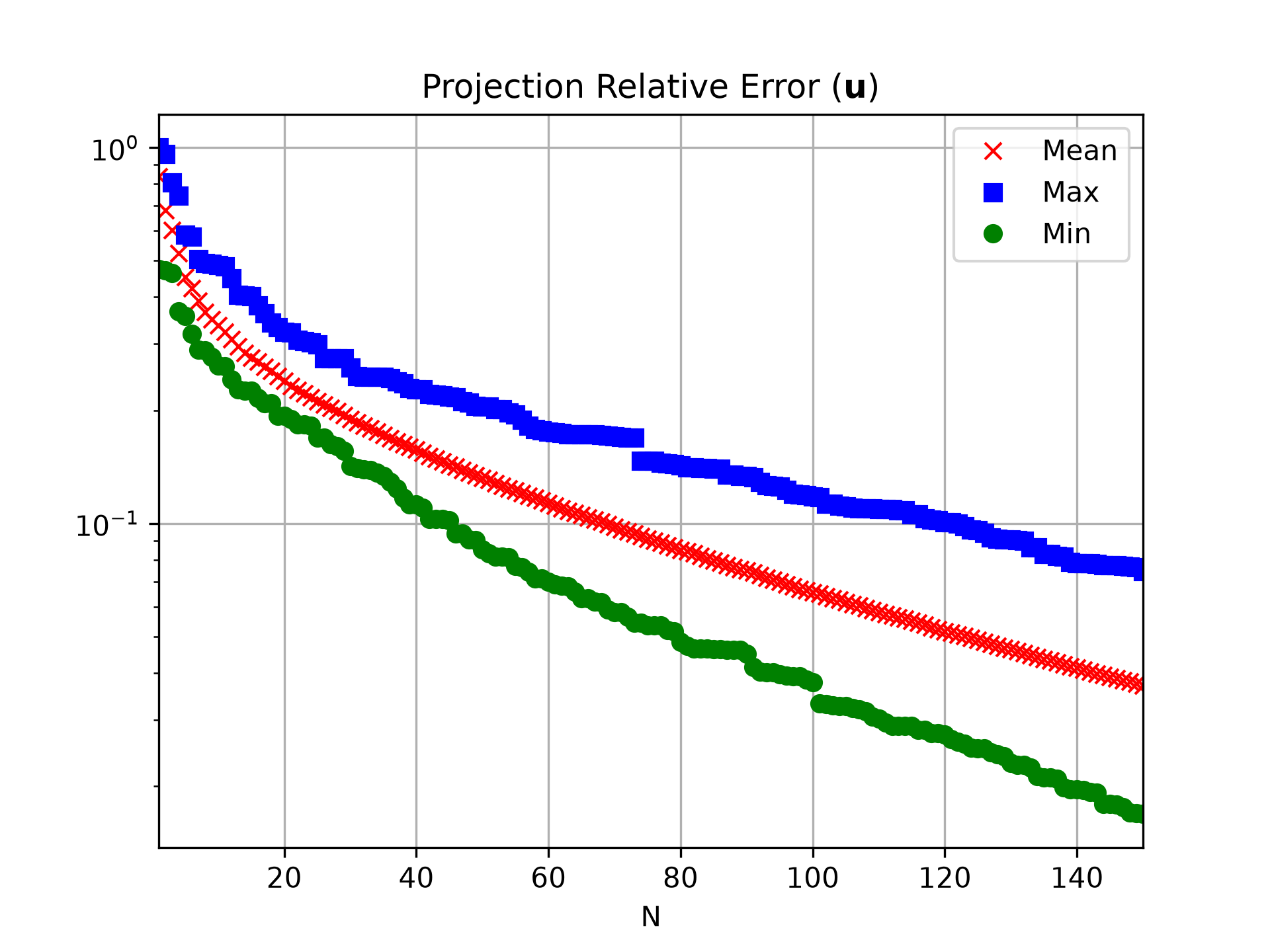}
\caption{Test case \ref{sec:3d}: Mean, maximum and minimum relative projection error of $\alpha$ (left) and $\uu$ (right) depending on the number of POD modes.}
\label{fig:3d-proj}
\end{figure}

The same trend is observed on the projection errors of the training snapshots (Figure~\ref{fig:3d-proj}). On average, the relative error drops from about $4\%$ to $2\%$ for $\alpha$ and from about $19\%$ to $8.5\%$ for $\uu$ when going from 30 to 80 modes.

\begin{figure}[ht!]
\centering
\includegraphics[width=0.48\textwidth]{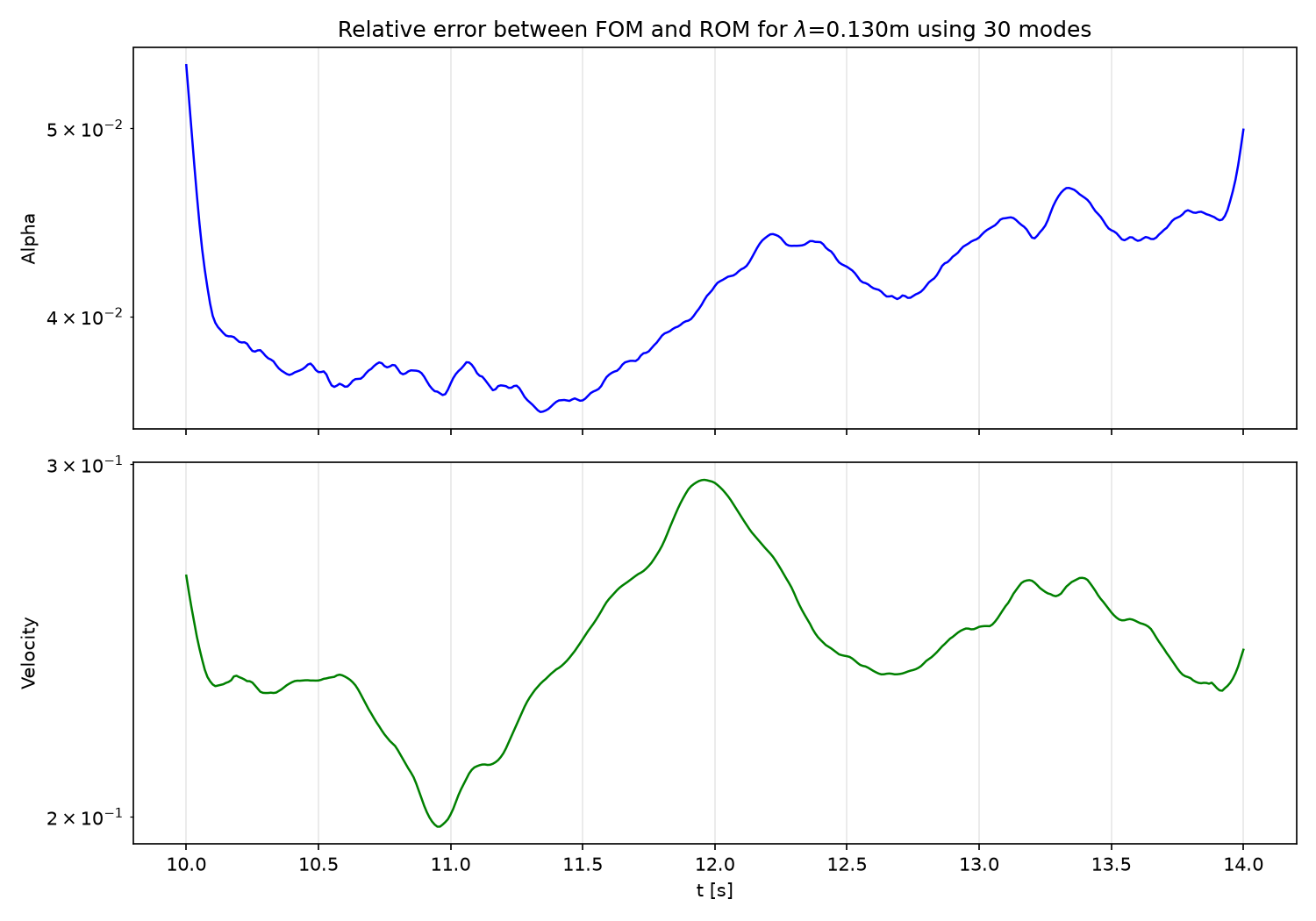}\hfill
\includegraphics[width=0.48\textwidth]{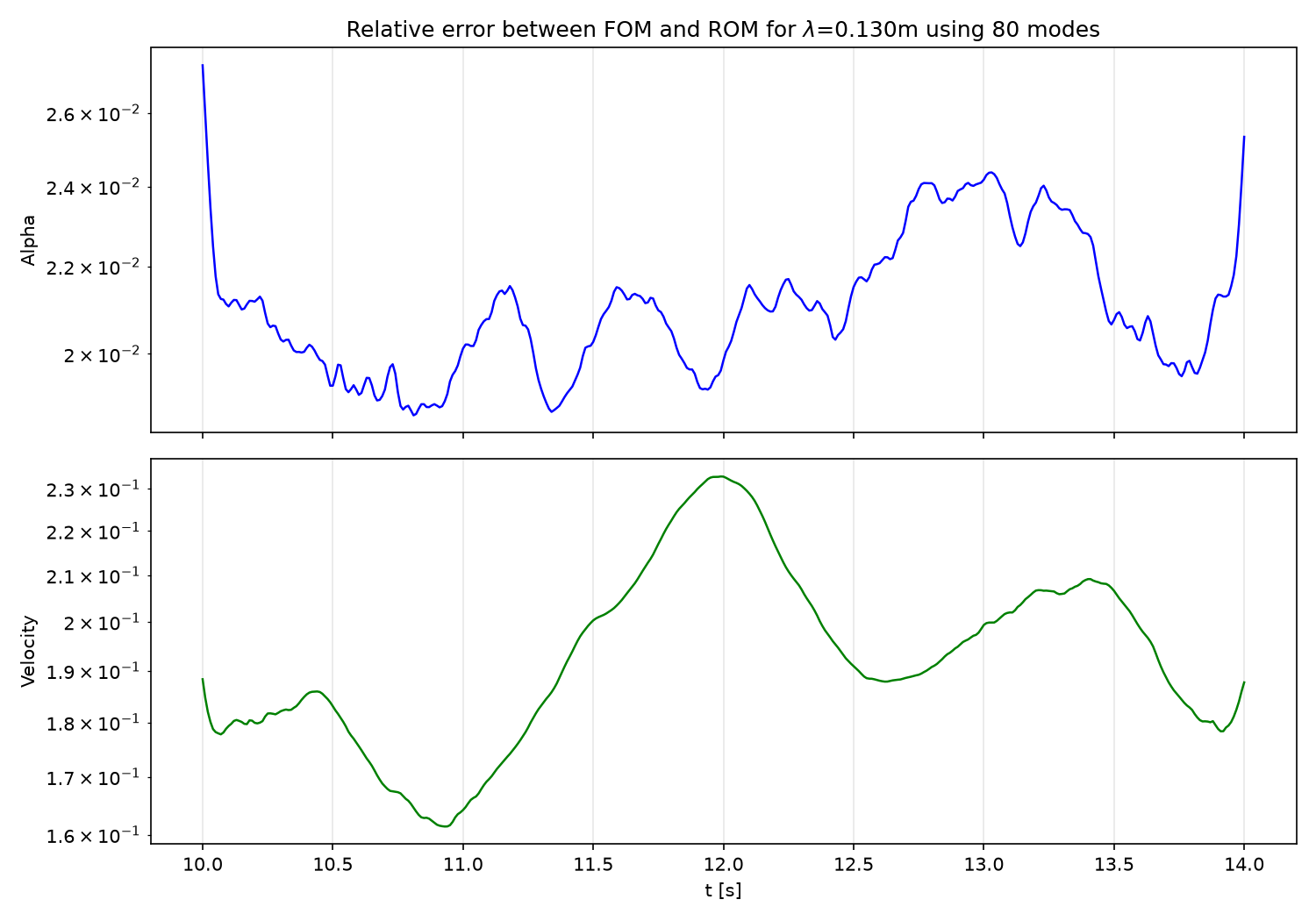}
\caption{Test case \ref{sec:3d}: Relative $L^2$ error between the FOM and the ROM for $\alpha$ (top) and $\uu$ (bottom) at $\lambda=0.13$\,m, with 30 (left) and 80 (right) modes per field.}
\label{fig:3d-err-time}
\end{figure}

We now run the proposed ROM for $\lambda=0.13$\,m, that it is inside $\Lambda$ but different from the snapshots, over the time interval $[10,14]$\,s. The relative $L^2$ errors are displayed in Figure~\ref{fig:3d-err-time}. 

In contrast with the 2D test case, where with $30$ modes increase the error after $t\approx12.5$\,s, both reduced models remain stable over the whole window and their errors do not accumulate in time. With 30 modes, the error lies between $3.5\%$ and $5.5\%$ for $\alpha$ and between $20\%$ and $30\%$ for $\uu$; with 80 modes, these ranges become $1.9$--$2.7\%$ and $16$--$23\%$. The error of the velocity follows the same oscillation for both bases, with a maximum around $t=12$\,s, which suggests that it is associated with particular phases of the wave--pile interaction.

\begin{figure}[ht!]
\centering
\includegraphics[width=0.48\textwidth]{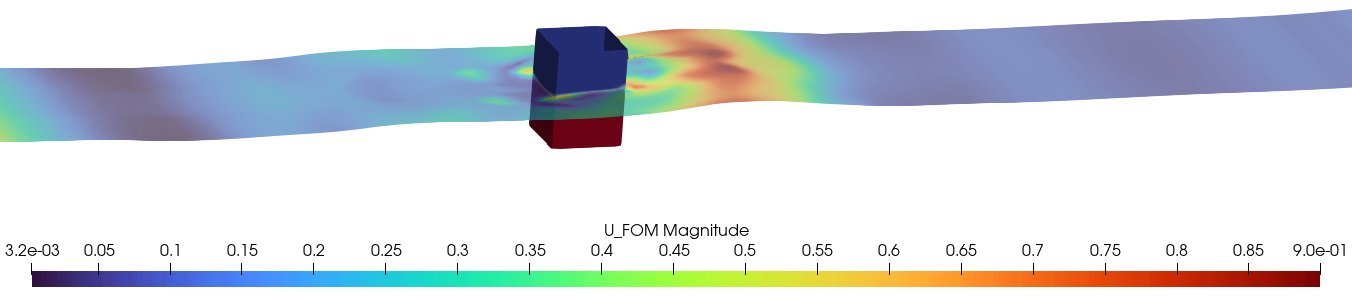}\hfill
\includegraphics[width=0.48\textwidth]{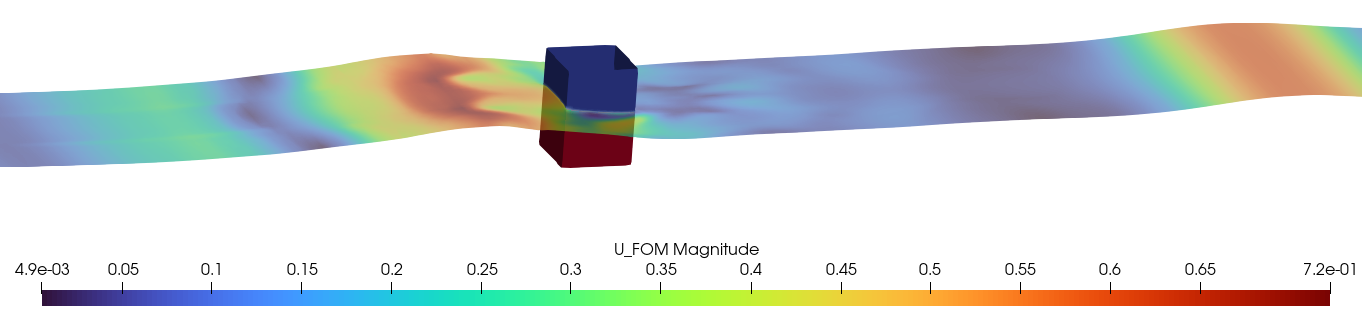}\\[4pt]
\includegraphics[width=0.48\textwidth]{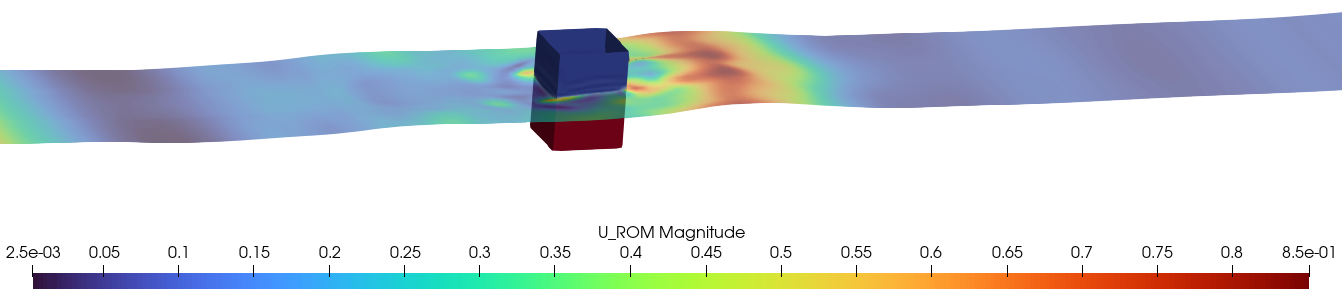}\hfill
\includegraphics[width=0.48\textwidth]{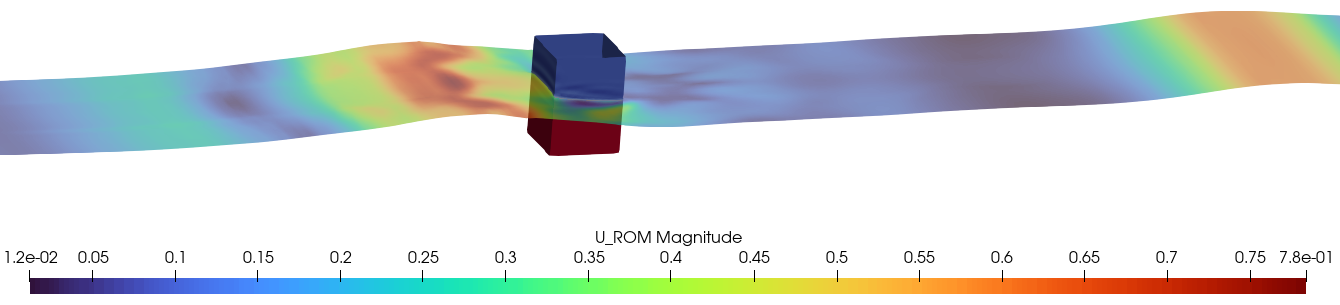}
\caption{3D case: free surface ($\alpha=0.5$) coloured by the velocity magnitude, and volume fraction on the pile (red: water, blue: air), for $H=0.13$\,m at $t=11$\,s (left) and $t=13$\,s (right): FOM (top) and ROM (bottom) with $N_\alpha=N_u=80$ modes.}
\label{fig:3d-fields}
\end{figure}

Figure~\ref{fig:3d-fields} compares the free surface ($\alpha=0.5$) computed by the FOM and by the ROM with 80 modes at $t=11$\,s and $t=13$\,s, coloured by the velocity magnitude; the volume fraction is also shown on the faces of the pile (red: water, blue: air). In both cases, the ROM reproduces the deformation of the free surface around the pile and the distribution of the velocity. The main difference is a slightly more diffuse interface on the faces of the pile in the ROM solution.

\begin{figure}[ht!]
\centering
\includegraphics[width=0.48\textwidth]{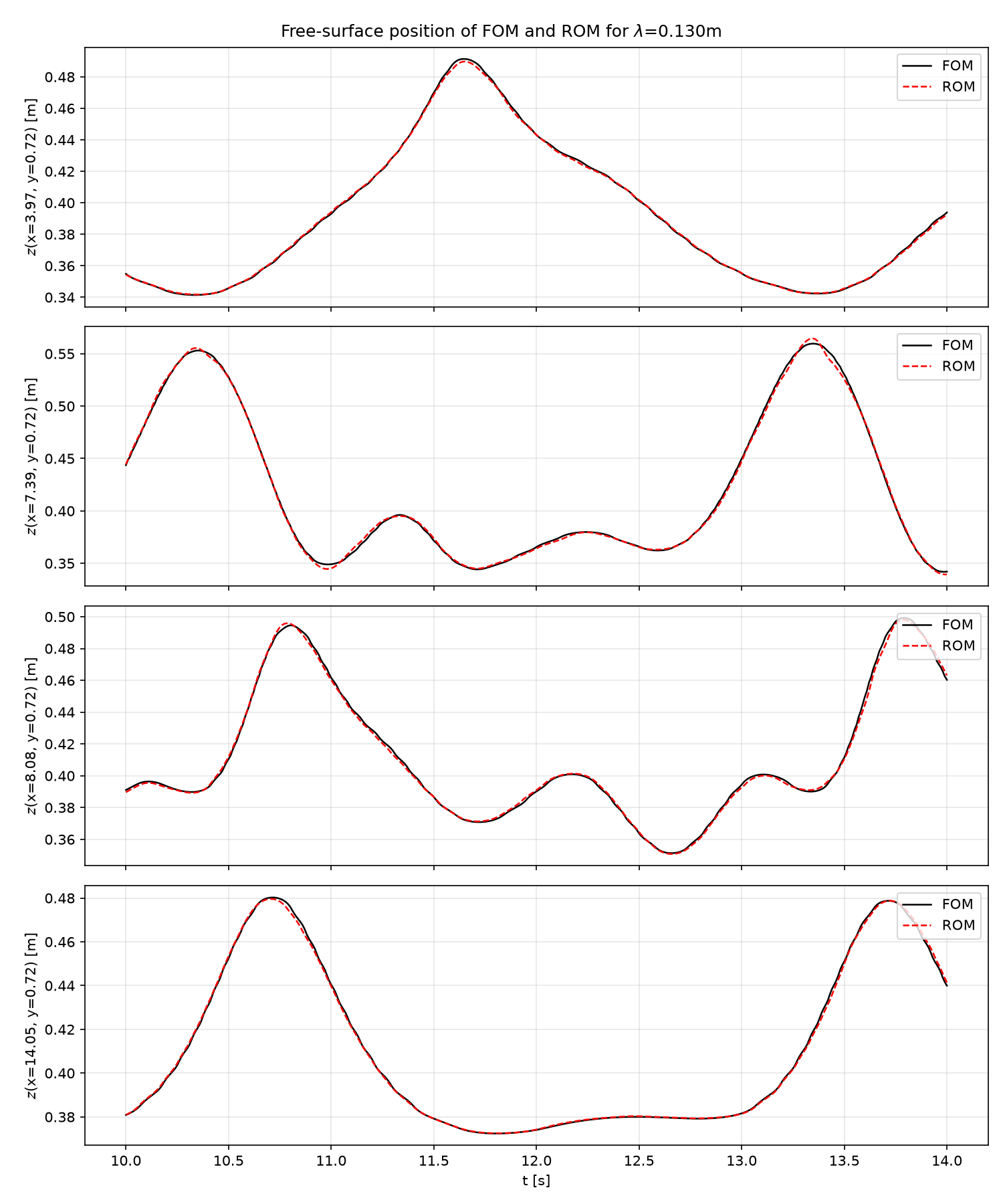}\hfill
\includegraphics[width=0.48\textwidth]{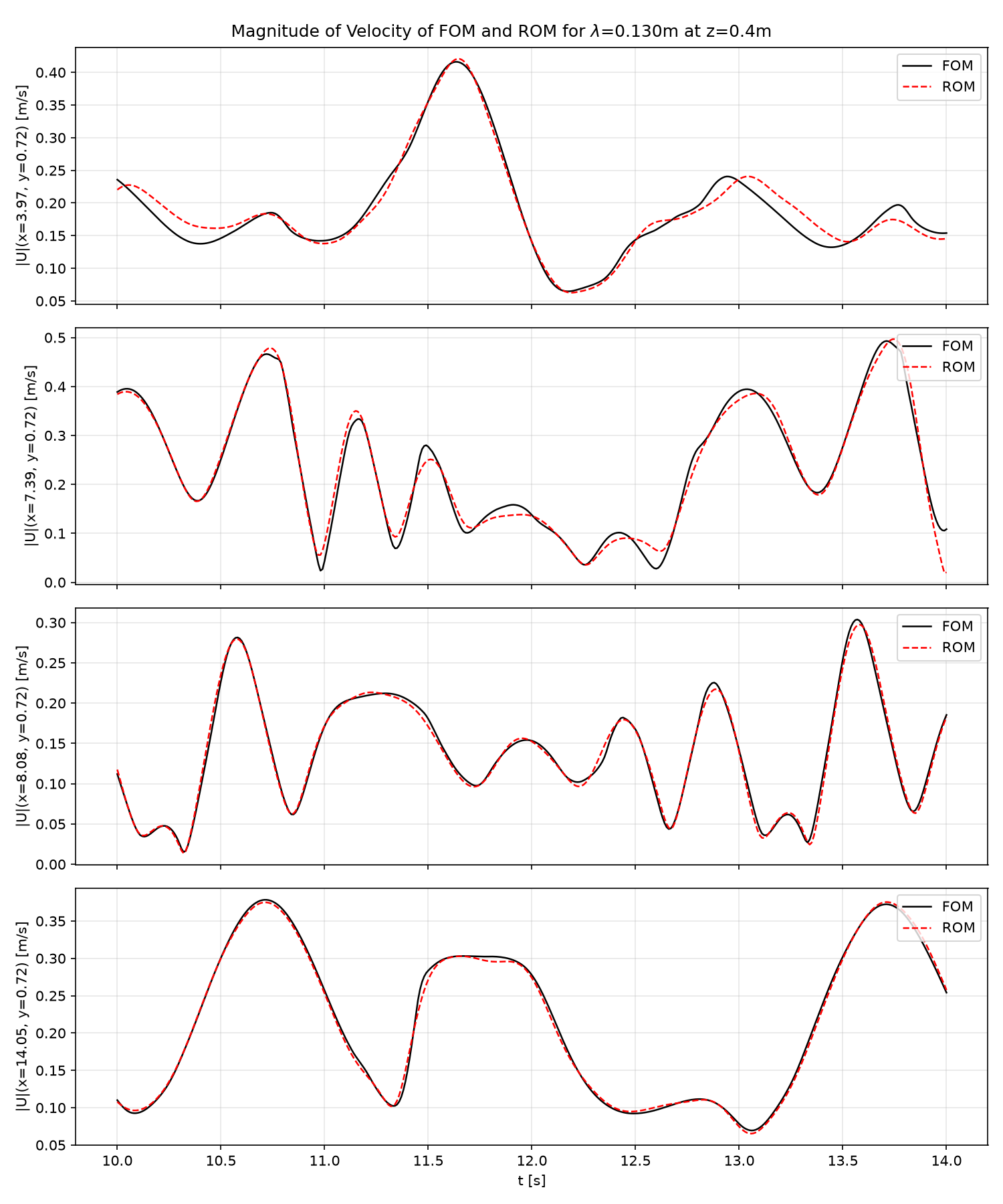}
\caption{Test case \ref{sec:3d}: Free-surface position (left) and velocity magnitude at $z=0.4$\,m (right) given by the FOM and the ROM at the probes $x=3.97$, $7.39$, $8.08$ and $14.05$\,m, $y=0.72$\,m (top to bottom), for $H=0.13$\,m, using 80 modes per field.}
\label{fig:3d-probes}
\end{figure}

Moreover, a local view is given by four probes located at $y=0.72$\,m, close to the centre plane of the tank and of the pile: one in the incident region ($x=3.97$\,m), one just in front of the upstream face of the pile ($x=7.39$\,m, $0.11$\,m from it), one just behind its downstream face ($x=8.08$\,m, $0.08$\,m from it) and one far downstream of the pile ($x=14.05$\,m). Figure~\ref{fig:3d-probes} shows, at these four probes, the free-surface elevation and the velocity magnitude at $z=0.4$\,m given by the FOM and by the ROM with $N_\alpha=N_u=80$ modes in the time interval $[10,14]$\,s.

The free-surface elevations of the FOM and the ROM are practically the same at the four probes, and the ROM captures the amplification of the crests in front of the pile due to the reflection of the waves.

The velocity magnitude is a more severe indicator, since $z=0.4$\,m is the still water level and the probes are alternately in the water and in the air. The ROM reproduces it accurately behind the pile and near the outlet, while some discrepancies remain in front of the pile and in the incident region. This agrees with the global errors of Figure~\ref{fig:3d-err-time}: the velocity is the most difficult field to reduce in this configuration.

\begin{figure}[ht!]
\centering
\includegraphics[width=\textwidth]{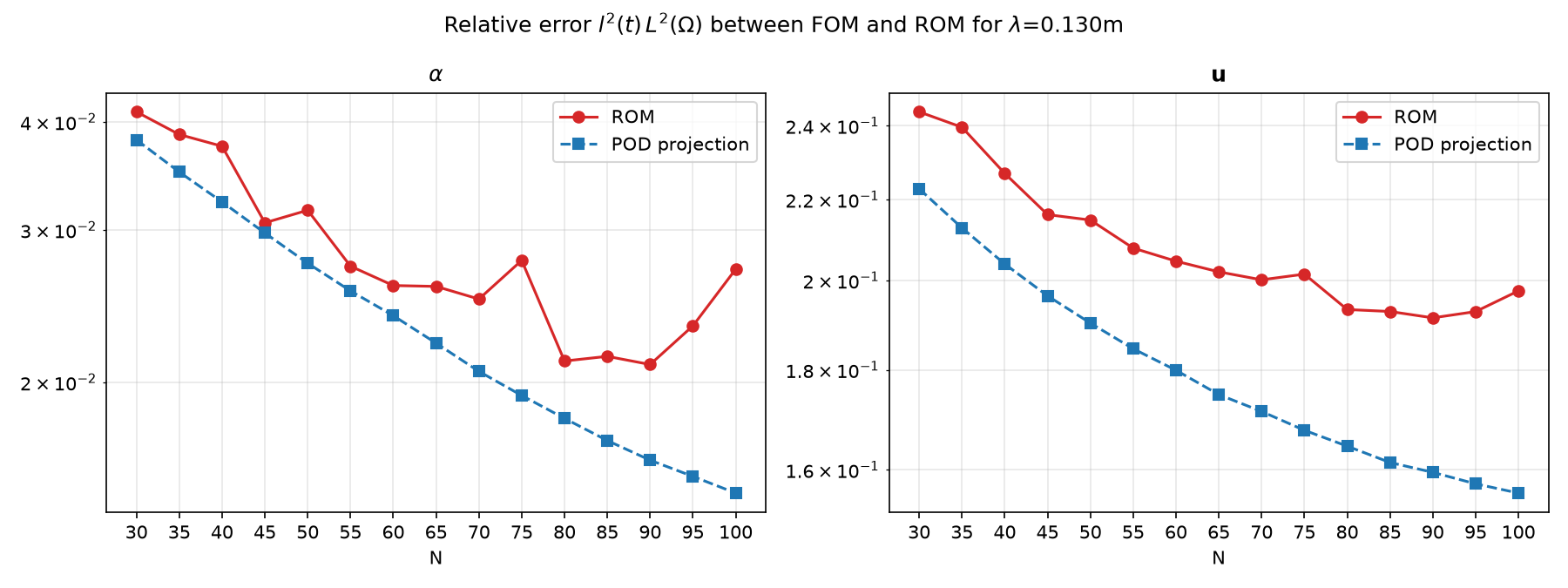}
\caption{Test case \ref{sec:3d}: Relative $\ell^2(L^2)$ error of the ROM and of the POD projection for $\alpha$ (left) and $\uu$ (right) at $\lambda=0.13$\,m depending on the number of POD modes.}
\label{fig:3d-l2l2}
\end{figure}

On the other hand, to see how accuracy improves as the number of basis functions increases, Figure~\ref{fig:3d-l2l2} reports the relative $\ell^2(L^2)$ errors \eqref{eq:rel-err} at $\lambda=0.13$\,m for $N=30,35,\dots,100$, together with the error of the best approximation in the POD basis. 

For a small number of POD modes, the ROM error is close to the projection error; for larger bases, the projection error keeps decreasing, as expected, whereas the ROM error levels off at about $2\cdot10^{-2}$ for $\alpha$ and $0.19$ for $\uu$, which supports the choice of 80 modes.

Finally, to see the improvements of the ROM in the CPU time (s), Table~\ref{tab:cpu-3d} compares the computing times needed to run the simulations in the time interval $[10,14]$\,s for $\lambda=0.13$\,m. 

\begin{table}[ht!]
\centering
\renewcommand{\arraystretch}{1.2}
\begin{tabular}{lcc}
\toprule
& CPU Time (s) & Speed-up\\
\midrule
FOM (6 processors) & 1869 & 1\\
OpInf ROM ($N_\alpha=N_u=30$) & 0.07 & $26\,700$\\
OpInf ROM ($N_\alpha=N_u=80$) & 2.8 & $ 670$\\
\bottomrule
\end{tabular}
\caption{Test case \ref{sec:3d}: CPU time (s) and speed-up of the ROM with respect to the FOM for $\lambda=0.13$\,m in the time interval $[10,14]$\,s.}
\label{tab:cpu-3d}
\end{table}

Table~\ref{tab:cpu-3d} shows a large speed up of the ROM with respect to the FOM, even though the FOM is run in parallel on 6 processors and the ROM in serial on a single core. The improvement is larger than in the 2D case (Table~\ref{tab:cpu}), since the cost of the FOM grows with the number of cells while that of the ROM does not.

\begin{figure}[ht!]
\centering
\includegraphics[width=0.48\textwidth]{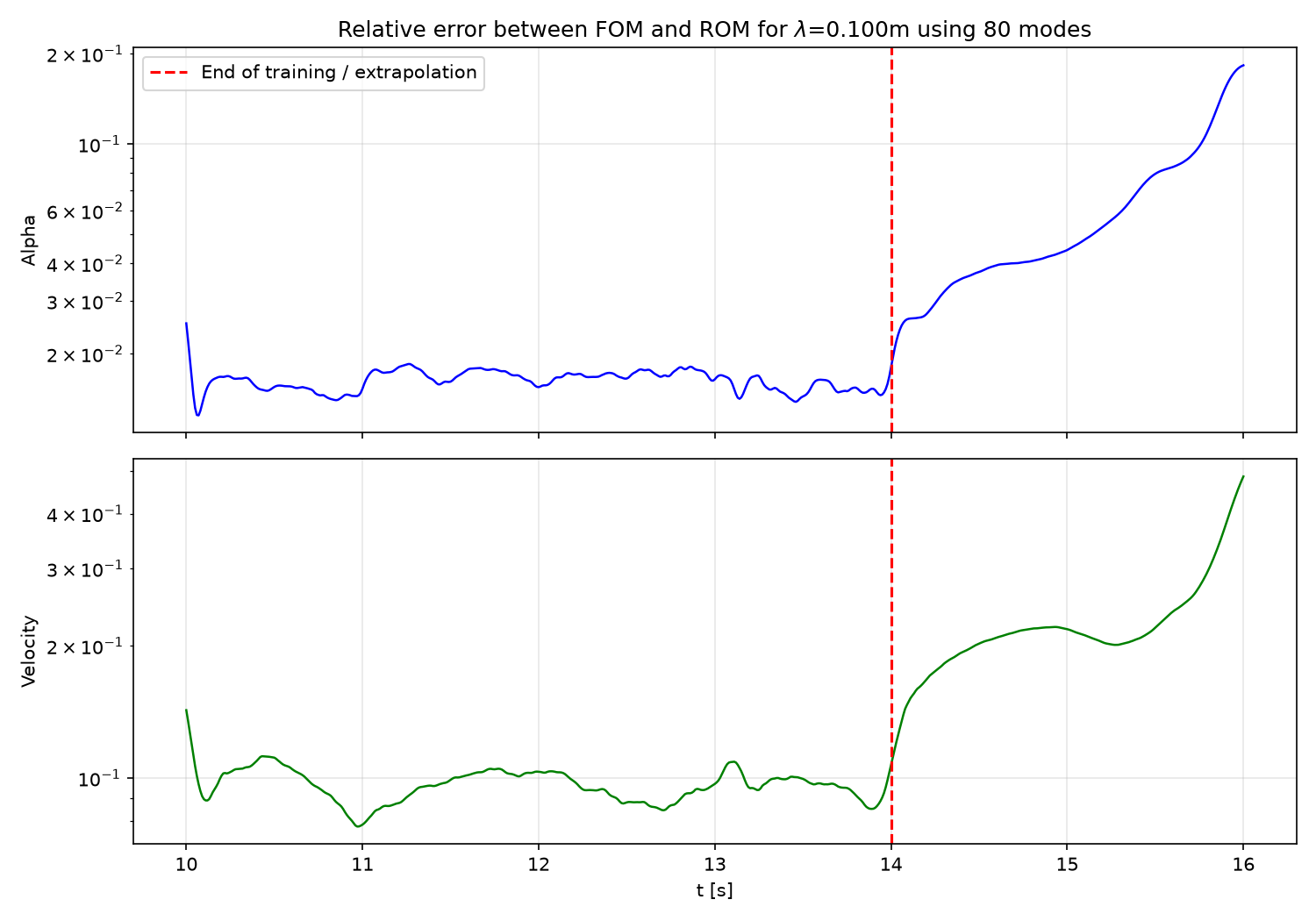}\hfill
\includegraphics[width=0.48\textwidth]{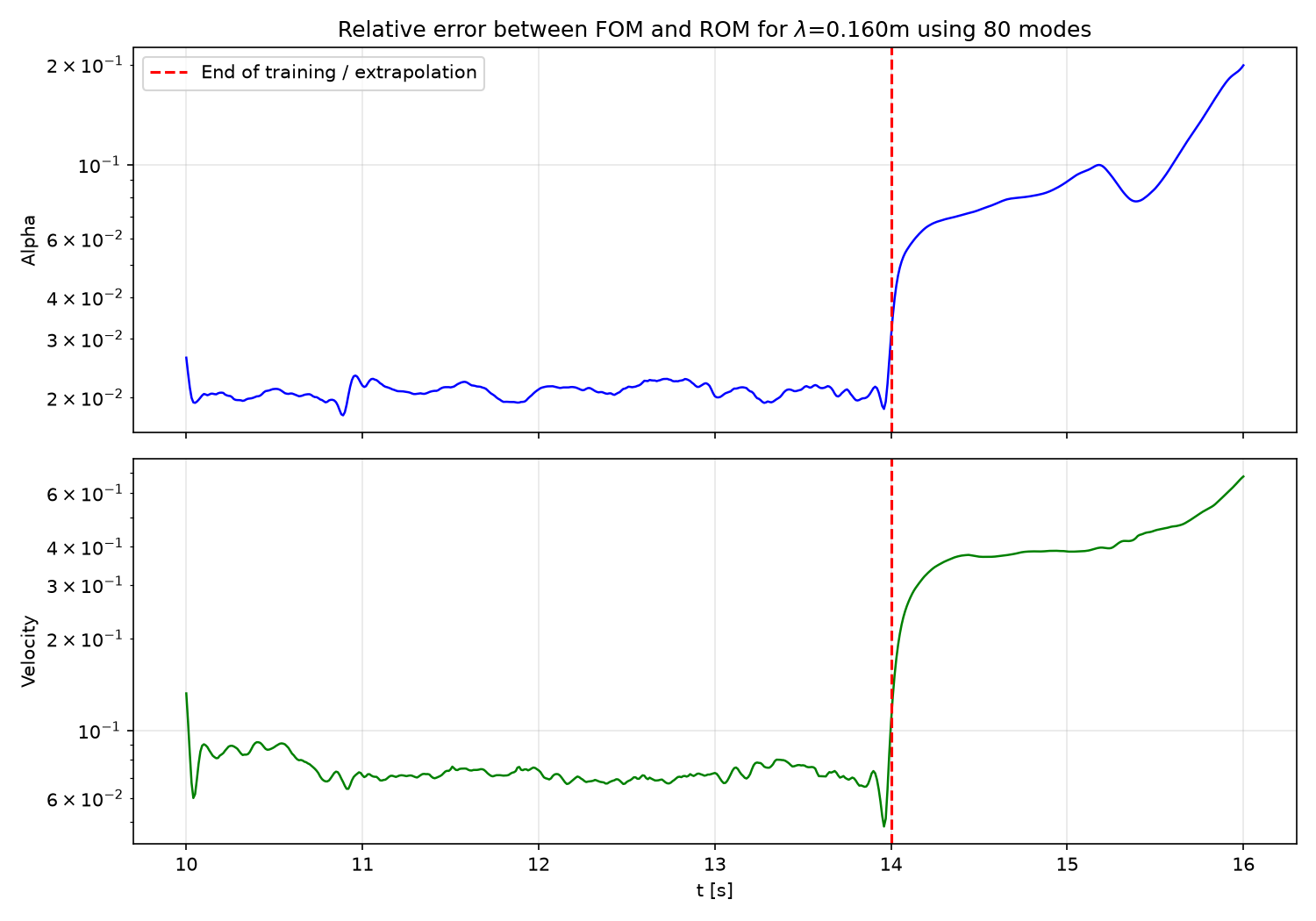}
\caption{Test case \ref{sec:3d}: Relative error between the FOM and ROM for $\alpha$ (top) and $\uu$ (bottom) in the time interval $[10,16]$\,s for $\lambda=0.10$\,m (left) and $\lambda=0.16$\,m (right) using $N_{\alpha} = N_{\uu} = 80$.}
\label{fig:3d-extrap}
\end{figure}

Lastly, to see how the ROM is working on an extrapolation regime, we run it up to $t=16$\,s for $\lambda=0.10$\,m and $\lambda=0.16$\,m, the extreme values of the training set (Figure~\ref{fig:3d-extrap}). Inside the training time interval, the errors are clearly lower than at $\lambda=0.13$\,m, which confirms that the error for this value is mainly due to the parametric interpolation. Beyond $t=14$\,s, the error grows in all cases and it keeps increasing until the end of the simulation.

\section{Conclusion}\label{sec:conclusion}

In this work, we have presented a ROM for two-phase free-surface flows described by the VOF approach. Since intrusive Galerkin projection requires access to the discretised operators of the FOM, which are not available in general for industrial codes, we have built a non-intrusive reduced model by Operator Inference. The structure of the reduced model is derived from the continuous equations: thanks to the affine dependence of the density and the viscosity on the volume fraction, all the terms are polynomial in the unknowns, which leads to a coupled reduced model with a cubic term. Moreover, since the number of unknown coefficients grows rapidly with the number of modes and becomes much larger than the number of snapshots, we have proposed to solve the regularised least-squares problems in their dual form, which gives the same solution at a much lower computational cost.

The proposed OpInf--ROM has been trained with snapshots computed by the finite volume solver olaFlow, which has been treated as a black box, and assessed on two test cases. The 2D wave flume (see Section \ref{sec:testcase2D}) has shown that, with a sufficient number of modes, the ROM is stable and accurate for values of the wave height that are not in the training set, with errors of the same order as those of the POD projection. The 3D wave tank with a pile (see Section \ref{sec:3d}), a more complex configuration in which the waves are reflected and diffracted by the structure, has shown that the method extends to three-dimensional flows without any modification, with good accuracy as well in the parametric interpolation regime. In both cases, the ROM reproduces not only the global fields but also the local quantities, such as the free-surface elevation and the velocity at probes, with speed-ups of two to four orders of magnitude with respect to the FOM.

In time extrapolation, the error of the ROM grows beyond the training window. This behaviour was expected, since the inferred operators have only been trained on a finite time interval and the boundary forcing, which is periodic in time, is modelled by constant source terms.

Several extensions of this work are possible. First, we have observed that the reduced volume fraction takes values outside $[0,1]$ near the free surface, between about $-0.1$ and $1.1$, so constraints could be added to the least-squares problems to enforce $\alpha_r\in[0,1]$. Second, the time extrapolation could be improved, for instance by including time-periodic source terms in the reduced model. Finally, in the 3D case, the error of the velocity is mainly due to the POD basis, which could be enriched by increasing the number of training values of the parameter.

\paragraph{Acknowledgments}

This work has been supported by the Project Région Nouvelle Aquitaine AAPR2025A-2024-39912510 (MorRiskEnv) and the Spanish Government Project PID2025-168603-OB-I00 (ROMANCE). Moreover, this work received government funding managed by the French National Research Agency under France 2030, reference ANR-25-EXIR-0003.

\bibliographystyle{plain}
\bibliography{reference}

\end{document}